%% file: main-working.tex
\documentclass[11pt,letterpaper]{article}
\usepackage[margin=1in]{geometry}

\usepackage{hyperref}
\hypersetup{colorlinks=true,citecolor=red}

\usepackage[T1]{fontenc}
\usepackage{lmodern}
\usepackage{mathtools}
\input{envs-working}

\usepackage{microtype,booktabs,float,thm-restate,caption}
\usetikzlibrary{arrows.meta}
\hypersetup{colorlinks=true,linkcolor=blue,citecolor=blue,urlcolor=blue}

\newcommand{\ALG}{\mathrm{ALG}}
\newcommand{\OPT}{\operatorname{OPT}}
\newcommand{\Top}{\operatorname{Top}}
\newcommand{\one}{\mathbf 1}
\newcommand{\argmin}{\operatorname*{arg\,min}}

\theoremstyle{definition}
\newtheorem{onlinealgorithm}[theorem]{Algorithm}
\theoremstyle{plain}
\numberwithin{equation}{section}

\def\DEBUG{true}
\ifdefined\DEBUG
	
	\def\rem#1{{\marginpar{\raggedright\scriptsize #1}}}
	\newcommand{\sjr}[1]{\rem{\small\textcolor{red}{$\bullet${\tiny #1}}}}
	
	\newcommand{\remove}[1]{{\color{lightgray} #1}}
\else
	
	\newcommand{\sjr}[1]{}
	\newcommand{\remove}[1]{}
\fi
\def\DEBUG{true}
\ifdefined\DEBUG
	
	\def\rem#1{{\marginpar{\raggedright\scriptsize #1}}}
	\newcommand{\msr}[1]{\rem{\small\textcolor{red}{$\bullet${\tiny #1}}}}
	
	\newcommand{\removems}[1]{{\color{lightgray} #1}}
\else
	
	\newcommand{\msr}[1]{}
	\newcommand{\removems}[1]{}
\fi

\title{Online Load Balancing under Symmetric Norms}
\author{Qingyun Chen\thanks{University of California, Santa Cruz. Email: \href{mailto:qchen161@ucsc.edu}{\texttt{qchen161@ucsc.edu}}. Supported in part by NSF grants CCF-2423106, CCF-2537126, and CCF-2535599.}
\and Sungjin Im\thanks{University of California, Santa Cruz. Email: \href{mailto:sim9@ucsc.edu}{\texttt{sim9@ucsc.edu}}. Supported in part by NSF grants CCF-2423106, CCF-2537126, and CCF-2535599.}
\and Sky Sirri\thanks{University of California, Santa Cruz. Email: \href{mailto:ssirri@ucsc.edu}{\texttt{ssirri@ucsc.edu}}. Supported in part by NSF grants CCF-2423106, CCF-2537126, and CCF-2535599.}}
\date{}

\begin{document}
\sloppy
\maketitle

\begingroup
\let\small\normalsize
\begin{abstract}
We study online load balancing on $M$ machines under an arbitrary
monotone symmetric norm.
\begin{itemize}[leftmargin=*]
\item \textbf{Unrelated machines.}
We give an $O(\log M)$-competitive algorithm, improving
the previous $O(\log^2 M)$ bound and matching the classical makespan
lower bound. This closes the gap for arbitrary symmetric norms up
to constant factors. The algorithm uses a new norm-dependent load
transformation within a separable exponential potential. The guarantee also holds
when each job offers a choice of additive load vectors.
\item \textbf{Related machines.}
We obtain a deterministic $O(\sqrt{\log M})$ upper bound and an
$\Omega((\log M/\log\log M)^\alpha)$ lower bound even for randomized
algorithms, where $\alpha=\log_4(3/2)\approx0.2925$.
The lower bound separates general symmetric norms from $\ell_q$
norm minimization, for which constant-competitive algorithms are
known. The upper bound rests on a norm-independent reduction to restricted fractional assignment on \(O(\log M)\) machine groups, with only constant loss, including online integral rounding. A weighted \(\ell_2\) approximation then yields the guarantee.
\end{itemize}
\end{abstract}
\endgroup
\clearpage

\input{intro-working}
\input{unrelated-ub-working}
\input{related-ub-working}

\input{related-lb-working}

\appendix
\input{app-unrelated-ub-working}

\input{app-related-others-working}
\input{app-related-poly-working}
\input{app-related-lb-working}

\section*{AI Methodology}
\label{sec:ai-methodology}
The initial discoveries underlying our main results
(Theorems~\ref{unrel:thm:main}, \ref{relub:thm:main},
and~\ref{rellb:thm:main}) were made by OpenAI Astra, which
materially affected these results and their proofs, including
those in the appendices. The tool also assisted with drafting
and revising parts of the manuscript. The authors examined and
refined the arguments, extracted and articulated the key ideas
and takeaways, and organized the exposition. The authors verified
the correctness and originality of all content, including
references, and take full responsibility for the paper.

\bibliographystyle{alpha}
\bibliography{references-working}

\end{document}

%% file: envs-working.tex
\usepackage{amsthm, amssymb}
\usepackage{graphicx}
\usepackage{algorithm}
\usepackage[noend]{algpseudocode}
\usepackage{xspace}
\usepackage{enumitem}
\usepackage{tabularx}
\usepackage{xcolor, soul}
\usepackage{graphicx} 
\usepackage{siunitx}

\usepackage{tikz}
\usetikzlibrary{shadows}
\usetikzlibrary{patterns}
\usepackage{wrapfig}
\usepackage{amsmath}
\usetikzlibrary{arrows.meta}

\usepackage{thmtools} %

\usepackage{cleveref}
\usepackage{nameref}

\pgfdeclarepatternformonly{my crosshatch dots}{\pgfqpoint{-1pt}{-1pt}}{\pgfqpoint{1pt}{1pt}}{\pgfqpoint{6pt}{6pt}}%
{
    \pgfpathcircle{\pgfqpoint{0pt}{0pt}}{.5pt}
    \pgfpathcircle{\pgfqpoint{3pt}{3pt}}{.5pt}
    \pgfusepath{fill}
}

\DeclareMathOperator{\E}{\mathbb E}

\newcommand{\R}{\mathbb{R}}

\newtheorem{theorem}{Theorem}[section]
\newtheorem{lemma}[theorem]{Lemma}

\newtheorem{proposition}[theorem]{Proposition}
\newtheorem{corollary}[theorem]{Corollary}
\newtheorem{definition}[theorem]{Definition}

\newtheorem{remark}[theorem]{Remark}

\def\+#1{\mathcal{#1}}

\newcommand{\by}{\textbf{y}}

%% file: intro-working.tex
\section{Introduction}
\label{sec:intro}

Online load balancing dates back to Graham's 1966 analysis of list
scheduling, one of the earliest worst-case guarantees for an
approximation algorithm~\cite{Graham66}. On $M$ identical machines,
his rule assigns each job to a currently least-loaded machine,
without knowing future arrivals, and is $(2-1/M)$-competitive for
makespan.\footnote{The competitive ratio is the worst-case ratio of
an algorithm's cost to the offline optimum $\OPT$, using expected
cost on each fixed input sequence for randomized algorithms.}

Research has since expanded well beyond makespan and $\ell_q$
objectives, with frameworks connecting load balancing to online
covering and packing~\cite{ABC16}. Subsequent work has developed increasingly general
algorithms for norm objectives, extending to norm compositions and
generalized scheduling~\cite{KMS23,KMS24,KMPS25}. Symmetric norms
occupy a natural intermediate position in this development: they
extend the classical $\ell_q$ objectives to the entire ranked load
distribution while retaining invariance under relabeling machines.

Offline, constant-factor approximation algorithms are known for
every symmetric norm even on unrelated machines~\cite{CS19,CS19b},
with the factor subsequently improved to $2+\varepsilon$~\cite{IS21}.
Despite this offline progress and the broader online frameworks,
two basic questions about symmetric norms have remained unresolved.

On unrelated machines, Kesselheim, Molinaro, and Singla obtained an
$O(\log^2 M)$ competitive ratio for arbitrary symmetric norms and
an $O(\log M)$ ratio for top-$K$ norms~\cite{KMS23}.
The latter matches the classical $\Omega(\log M)$ lower bound for
makespan, which holds even for randomized algorithms against an
oblivious adversary~\cite{ANR95}.
Subsequent work developed broader frameworks~\cite{KMS24,KMPS25},
but the best known competitive ratio for arbitrary symmetric norms
remained $O(\log^2 M)$.
An $O(\log M)$ guarantee remained open even for the subclass of
ordered norms.
On related machines, a widely studied special case in which
processing times are determined by job sizes and machine speeds,
constant-competitive algorithms are known for $\ell_q$
norms~\cite{ImEtAl}.

\begin{itemize}[leftmargin=*]
\item \emph{On unrelated machines, is the additional logarithmic loss
necessary for general symmetric norms, or can it be eliminated?}
\item \emph{On related machines, does a constant competitive ratio
extend from $\ell_q$ norms to every symmetric norm?}
\end{itemize}

This paper answers both questions.\footnote{The initial discoveries
underlying our results were made by OpenAI Astra; see the
\hyperref[sec:ai-methodology]{AI methodology statement} at the end of
the paper.} On unrelated machines, we give
an $O(\log M)$-competitive algorithm, eliminating the additional
logarithmic loss (Theorem~\ref{unrel:thm:main}). The guarantee also
holds in the more general setting in which each job offers a choice
of additive load vectors. On related machines, we obtain an
$O(\sqrt{\log M})$ upper bound and a superconstant lower bound even
for randomized algorithms (Theorems~\ref{relub:thm:main}
and~\ref{rellb:thm:main}). The lower bound rules out extending the
constant guarantee for $\ell_q$ norms to all symmetric norms.

\subsection{Problem definition and symmetric norms}
\label{sec:problem}

There are $M\ge2$ machines. Jobs arrive one at a time, and each job must be assigned integrally and irrevocably before the next job arrives.
In the \emph{identical-machine model}, job $j$ reveals a processing time $p_j$ that is the same on every machine.
In the \emph{related-machine model}, machine $i$ has a fixed positive speed $s_i$, known before any jobs arrive; 
job $j$ reveals a size $p_j$, and its processing time on machine $i$ is $p_{ji}=p_j/s_i$.
In the \emph{unrelated-machine model}, job $j$ reveals an arbitrary vector of processing times $\mathbf p_j=(p_{j1},\ldots,p_{jM})\in\R_{\ge0}^M$.
These models form a hierarchy: identical machines are a special case of related machines, which are a special case of unrelated machines.
If job $j$ is assigned to machine $i_j$, the final load vector $L=(L_1,\ldots,L_M)$ is given by
\[
 L_i=\sum_{j:\,i_j=i}p_{ji}.
\]
In the more general \emph{online load-choice model}, each job $j$
reveals a nonempty finite set
$\mathcal V_j\subseteq\R_{\ge0}^M$ of options, and the algorithm
must choose one vector $v_j\in\mathcal V_j$ immediately and
irrevocably. Its final load vector is $L=\sum_j v_j$.
An option may add load to several machines simultaneously.
Unrelated-machine scheduling is the special case with options
$p_{ji}e_i$, where $e_i$ is the $i$th unit vector. Our unrelated-machine
upper bound also holds in this model.

\paragraph{Symmetric norms.}
Following~\cite{CS19,KMS23}, a norm $\Psi:\R^M\to\R_{\ge0}$ is
\emph{symmetric} if it's invariant under coordinate permutations,
and \emph{monotone} if $0\le x\le y$ implies $\Psi(x)\le\Psi(y)$.
Our machine-load objective is assumed to have both properties;
permutation invariance alone
does not imply monotonicity. Convexity follows from the norm axioms,
specifically homogeneity and the triangle inequality.
Our objective is to minimize $\Psi(L)$ for a norm fixed and known
to the algorithm before any jobs arrive.
For brevity, unless stated otherwise, we use ``symmetric norm''
to mean a monotone symmetric norm.

Examples include the $\ell_q$ norms for $1\le q\le\infty$ and
\emph{ordered norms}
\[
 \Psi(x)=\sum_{k=1}^M w_k|x|_k^\downarrow,
 \qquad w_1\ge\cdots\ge w_M\ge0,\quad w_1>0,
\]
where $|x|_k^\downarrow$ is the $k$th largest absolute coordinate.
The weights apply to load ranks, rather than to particular machines.
Taking the first $K$ weights to be one and the rest zero gives the
\emph{top-$K$ norm}
\[
 \Top_K(|x|)=\sum_{k=1}^K |x|_k^\downarrow.
\]
This interpolates between makespan ($\ell_\infty$, when $K=1$)
and total load ($\ell_1$, when $K=M$), measuring congestion across
the $K$ busiest machines. For example, the load vectors
$(4,4,0,0)$ and $(4,2,2,0)$ both have total load $8$ and makespan $4$,
but their top-$2$ costs are $8$ and $6$, respectively.
Ordered norms can emphasize several load ranks at once, allowing
objectives that distinguish the load distribution beyond its sum
and maximum without privileging particular machine identities.
Nonnegative linear combinations (with at least one positive coefficient)
and finite maxima of symmetric norms are also symmetric norms.
These operations let one objective combine several measures of congestion.
For further examples of symmetric norms and their applications,
see~\cite{CS19,KMS23}.

\subsection{Our results}

As a baseline, Graham's list scheduling is $2$-competitive simultaneously
for every symmetric norm on identical machines~\cite[Theorem~5.2]{IS21}.
We establish the following guarantees for the two more general models.

\begin{enumerate}[leftmargin=*]
\item \emph{Unrelated machines: a tight logarithmic guarantee.}
We give an $O(\log M)$-competitive online algorithm for every
symmetric norm (Theorem~\ref{unrel:thm:main}), improving the previous
$O(\log^2 M)$ bound \cite{KMS23} and matching the makespan lower bound for
randomized algorithms~\cite{ANR95}.
The same algorithm and analysis give this guarantee in the online
load-choice model, independently of the number of options per job;
see Appendix~\ref{unrel:sec:vector-options}.

\item \emph{Related machines: upper and lower bounds.}
We give a deterministic $O(\sqrt{\log M})$-competitive online
algorithm for every symmetric norm (Theorem~\ref{relub:thm:main}).
We also construct a family of symmetric norms and related-machine
instances requiring competitive ratio
$\Omega((\log M/\log\log M)^\alpha)$ even for randomized algorithms,
where $\alpha=\log_4(3/2)\approx0.2925$
(Theorem~\ref{rellb:thm:main}). This separates general symmetric
norms from the constant-competitive $\ell_q$ setting.
The upper and lower bounds have different exponents, leaving the
precise competitive ratio for related machines open.
\end{enumerate}

Neither upper-bound algorithm requires advance knowledge of the
offline optimum. Table~\ref{tab:results} compares these results with
previous guarantees for related and unrelated machines.

\begin{table}[htbp]
\centering
\normalsize
\renewcommand{\arraystretch}{1.2}
\begin{tabularx}{\linewidth}{@{}lc
  >{\raggedright\arraybackslash}p{0.46\linewidth}
  >{\raggedright\arraybackslash}X@{}}
\toprule
Setting & Bound & Previous / Ours & Takeaway \\
\midrule
Related & UB
& Previous: $O(\log^2 M)$~\cite{KMS23}\newline
  {\bfseries\boldmath Ours: $O(\sqrt{\log M})$}
  (Theorem~\ref{relub:thm:main})
& Reduction to restricted fractional group scheduling and
  approximation by a weighted $\ell_2$ norm. \\
\addlinespace[2pt]
& LB
& Previous: $\Omega(1)$ (trivial)\newline
  {\bfseries\boldmath Ours:
  $\Omega((\log M/\log\log M)^\alpha)$}
  (Theorem~\ref{rellb:thm:main})
& Separation from the constant-competitive $\ell_q$ setting. \\
\midrule
Unrelated & UB
& Previous: $O(\log^2 M)$~\cite{KMS23}\newline
  {\bfseries\boldmath Ours: $O(\log M)$}
  (Theorem~\ref{unrel:thm:main})
& A smooth load transformation $h$. \\
\addlinespace[2pt]
& LB
& Previous: $\Omega(\log M)$~\cite{ANR95}
& \\
\bottomrule
\end{tabularx}
\captionsetup{font=normalsize}
\caption{Competitive ratios for online load balancing under arbitrary
symmetric norms on $M$ machines. UB and LB denote upper and lower bounds.
All upper bounds are deterministic,
and all lower bounds hold even for randomized algorithms.
Our results appear in bold. The previous related-machine upper bound
follows from the unrelated-machine guarantee. For related machines,
$\alpha=\log_4(3/2)\approx0.2925$.}
\label{tab:results}
\end{table}

Very recently, Kesselheim, Molinaro, Patton, and Singla informed us that they independently obtained an $O(\log M)$-competitive algorithm for integral online load balancing under arbitrary symmetric norms in the unrelated-machine and online load-choice models (personal communication, 2026).

\subsection{Our approach}
\label{sec:approach}

\paragraph{Unrelated machines: transforming the loads.}
Our main observation is that the classical separable exponential potential for makespan can be adapted to arbitrary symmetric norms through a norm-dependent load transformation.

Kesselheim, Molinaro, and Singla~\cite{KMS23} introduced
gradient-stable approximations, obtaining the first polylogarithmic
competitive guarantees for arbitrary symmetric norms in online load
balancing. Their framework also applies to bandit problems and norm
compositions beyond symmetric objectives. It approximates the norm
by a function whose marginal costs cannot decrease too sharply as
loads increase.
For top-$K$ norms, they obtain such an approximation by smoothing
both the loads and the cutoff $K$, yielding an $O(\log M)$
competitive ratio. To handle an arbitrary symmetric norm, they
approximate it by a maximum of scaled top-$K$ norms and combine
their smooth approximations. This reduction incurs an additional
$O(\log M)$ loss, leading to $O(\log^2 M)$ competitiveness.

Their subsequent $p$-supermodular framework~\cite{KMS24} gives a
unified approach to load balancing, covering, packing, and stochastic
probing. For load balancing, it yields a particularly clean greedy
analysis: if the $p$th power of a norm
has increasing marginal costs, a telescoping comparison yields an
$O(p)$ competitive ratio. Through Orlicz norms, they obtain
constant-factor approximations of top-$K$ norms by
$O(\log M)$-supermodular norms; they also obtain this approximation
for every Orlicz norm, yielding $O(\log M)$ competitiveness for that
entire class. For general symmetric norms, however, they
again use the maximum-of-top-$K$ reduction, retaining its
$O(\log M)$ distortion. Expressing ordered norms as positive sums
of top-$K$ norms does not immediately avoid this loss: sums need
not preserve $p$-supermodularity with a comparable parameter.\footnote{For
example, $\|x\|_1+\|x\|_2$ is not $p$-supermodular for
$p=o(\sqrt M)$, although both summands are $2$-supermodular~\cite{KMS24}.}

To our surprise, with an appropriate norm-dependent load transformation,
the separable exponential form suffices for the optimal $O(\log M)$
guarantee. Our algorithm greedily minimizes
the increase in
\[
  \Phi(L)=\sum_i e^{h(L_i)},
\]
where $h$ adapts the penalty to the given norm. For top-$K$, the
penalty $e^{h(t)}$ grows exponentially until it reaches $M/K$,
then continues linearly. This interpolates between the two classical
objectives: makespan ($K=1$) gives the familiar exponential penalty
followed by a linear tail,\footnote{The linear tail is not needed for
the makespan guarantee; see Section~\ref{unrel:sec:potential}.}
whereas total load ($K=M$) gives a linear penalty from the start.
In the latter case, minimizing the potential increase simply assigns
each job to a machine on which its processing time is smallest.

We reverse-engineer $h$ from the increment bound needed by the
usual telescoping comparison. After normalizing the optimum to one,
we seek to bound the potential increase from adding an offline
load vector by a fixed fraction of the current potential plus a
controlled additive term. The norm's values on flat vectors---vectors
with $k$ ones and zeros elsewhere---bound the $k$th largest offline
load. We use these bounds to choose a single transformation $h$ that
controls the potential increase from adding offline loads at all
ranks simultaneously. The bound permits an additive contribution
of order $M/k$ at rank $k$; summing these contributions incurs only
a harmonic $O(\log M)$ factor relative to the initial potential
$\Phi(0)=M$. This closes the comparison and bounds the total
potential by $O(M\log M)$, from which we obtain $O(\log M)$
competitiveness.

\paragraph{Related machines: reducing to restricted fractional scheduling.} The main challenge is to balance concentrating work on fast machines
against spreading it over more, possibly slower, machines.
The benefit of spreading depends on the norm, which weighs the
reduction in individual loads against the increased processing
times on slower machines. Fractional assignments can overstate this
benefit by splitting even a single indivisible job across many
machines. Im, Kell, Panigrahi, and Shadloo~\cite{ImEtAl} obtain
constant guarantees for $\ell_q$ norms through fractional assignment,
machine smoothing, and online rounding. Their smoothing modifies
machine counts according to the objective. For arbitrary symmetric
norms, however, changing these counts can substantially alter the
tradeoff between concentrating and spreading load.

We instead use standard dyadic grouping by speed rank, with fixed
group counts $1,1,2,4,\ldots$ and $r=O(\log M)$ groups.
Our main ingredient is a simple eligibility restriction: a group
containing $m_g$ machines may receive a fraction of a job only once
at least $m_g$ jobs of the same rounded size have arrived, including
the current job. This prevents a job from being spread over a large
group before enough jobs of its size have arrived. Eligibility
depends only on the input, so the online and offline fractional
assignments can be required to obey the same sets fixed at each
job's arrival.

Our key insight is that the \emph{same simple eligibility restriction
controls both the offline comparison and the online rounding loss},
for every symmetric norm. First, it admits an
offline fractional assignment whose cost is at most a constant
multiple of the unrestricted integral optimum. Second, every
restricted online fractional assignment can be rounded immediately
and integrally with only constant loss. Both guarantees hold for
\emph{every symmetric norm}, and the grouping, eligibility rule,
and rounding do not depend on the norm. This gives a
\emph{norm-independent reduction to restricted fractional group scheduling},
with each group's assigned work spread uniformly over its machines.

The reduced problem has only $r$ load coordinates. John's theorem
gives a fixed weighted $\ell_2$ norm $Q$ approximating the induced
group norm with distortion $O(\sqrt r)$. The fractional marginal-cost greedy algorithm of Gupta,
Krishnaswamy, and Pruhs~\cite{GKP12} is $2$-competitive for $Q$,
even with eligibility constraints.
Together with the constant losses in the reduction, this gives
$O(\sqrt{\log M})$ competitiveness.

The approximation is computed before any jobs arrive. Given a
polynomial-time constant-factor ball-optimization oracle
for $\Psi$, as used by Chakrabarty and Swamy~\cite{CS19}, both
preprocessing and the online algorithm run in polynomial time.
Our preprocessing uses their constant-factor approximation of
$\Psi$ by the maximum of polynomially many ordered norms.
The oracle approximately maximizes nonnegative linear objectives
over $\{x\ge0:\Psi(x)\le1\}$ and is used only during preprocessing;
Appendix~\ref{relub:app:preprocessing} gives the construction.

\paragraph{Lower bound: a recursive allocation game.}
We construct a game on $4^d$ coordinates whose norm is defined
recursively by maxima of paired sums. Each request allocates one
unit among specified coordinates. An unknown continuation makes
earlier online cost add to later cost, while offline places these
allocations in different terms of the maximum. This disadvantage
compounds across levels: every randomized online algorithm has
expected cost at least $(3/2)^d$, while the offline optimum is one.

The challenge is to reproduce the game's assignment restrictions
on related machines, where every job can use every machine, while
obtaining a symmetric objective. We represent each coordinate by a
machine group and each request by a job batch. We choose group sizes, speeds, and job sizes so that assigning
substantial work outside the intended groups is expensive.
Earlier groups have faster machines, but too few of them to absorb
much of the batch at low cost. Later groups have many more machines,
but each is much slower. Since each job is indivisible, the batch
can use at most one machine per job, preventing it from exploiting
those large machine counts to compensate for the lower speeds. This simulates the
assignment restrictions. In the objective, we retain the recursive
maximum-of-sums rule but replace each game coordinate by a scaled
global top-$k$ load sum, making the scheduling norm symmetric.
The scaling accounts for unequal group capacities, and geometric
separation controls contributions from other groups, preserving the
game cost up to constant factors. Relating the recursion depth to
$M$ gives the stated lower bound.

\subsection{Other related work}
\label{sec:other-related-work}

\paragraph{Identical machines.}
For offline makespan minimization, Hochbaum and Shmoys gave a
polynomial-time approximation scheme (PTAS)~\cite{HS87}.
Online, Graham's $2-1/M$ guarantee is not the end of the story:
Bartal, Fiat, Karloff, and Vohra gave a deterministic
$(2-\varepsilon)$-competitive algorithm for an absolute constant
$\varepsilon>0$~\cite{BFKV95}, breaking the asymptotic factor-two barrier.
Further improvements led to the algorithm of Fleischer and Wahl,
whose competitive ratio approaches
$1+\sqrt{(1+\ln 2)/2}<1.9201$ as $M$ grows~\cite{FW00}.
Rudin proved a lower bound of $1.88$ for deterministic algorithms
when $M$ is sufficiently large~\cite{Rudin01}.
These sharper constants concern makespan; its lower bound also
applies to the worst case over symmetric norms. For $\ell_q$ objectives on identical machines, Avidor, Azar,
and Sgall~\cite{AAS01} analyzed the competitive ratio of greedy
and developed online algorithms with better guarantees for
sufficiently many machines. For offline minimization of an arbitrary
symmetric norm, Ibrahimpur and Swamy gave a PTAS~\cite{IS21}.

\paragraph{Related machines.}
Hochbaum and Shmoys extended the offline makespan PTAS to machines
of different speeds~\cite{HS88}. 
In the online setting, Aspnes, Azar, Fiat, Plotkin, and
Waarts~\cite{AAF97} obtained a constant competitive ratio for
makespan, later improved by Berman, Charikar, and
Karpinski~\cite{BCK00}. Constant-competitive guarantees were
subsequently extended to $\ell_q$ norms, as discussed in
Section~\ref{sec:approach}.

\paragraph{Unrelated machines.}
Offline, Lenstra, Shmoys, and Tardos gave the classical
$2$-approximation for makespan and proved that a ratio below
$3/2$ is impossible unless $\mathrm{P}=\mathrm{NP}$~\cite{LST90}.
Azar and Epstein used convex programming to obtain a
$2$-approximation for every fixed $\ell_q$ norm with $q>1$, and
a $\sqrt{2}$-approximation for $\ell_2$~\cite{AE05}.
Im and Li subsequently improved these guarantees, including
a $\sqrt{4/3}$-approximation for $\ell_2$~\cite{IL23}.
For arbitrary symmetric norms, Chakrabarty and Swamy first gave
constant-factor approximations through a general framework for
minimum-norm and ordered optimization~\cite{CS19}, and then a
simpler $(4+\varepsilon)$-approximation for minimum-norm load
balancing~\cite{CS19b}. Ibrahimpur and Swamy improved this to
$2+\varepsilon$~\cite{IS21}. 
For online $\ell_q$ objectives, classical work gives an $O(q)$ guarantee,
with sharper bounds and improvements through randomization
studied by Caragiannis~\cite{AAG95,Car08}.
More recently, Borst and Kashaev improved the randomized guarantee
for minimizing the squared $\ell_2$ norm using semidefinite
programming and correlated online rounding~\cite{BK25}.
Molinaro developed algorithms that combine worst-case and
random-order guarantees for $\ell_q$ load balancing~\cite{Mol17}.
For unrelated machines and the general load-choice model,
gradient-stable approximations give $O(\min\{q,\log M\})$ for
$\ell_q$ norms, $O(\log M)$ for top-$K$ norms, and
$O(\log^2 M)$ for arbitrary symmetric norms~\cite{KMS23}.
Determining the tight competitive ratio for online load balancing
under arbitrary symmetric norms was explicitly posed as an open
question~\cite[Section~6]{KMS23}.

\paragraph{Fairness and other applications of norms.}
Symmetric norm objectives also connect load balancing to fairness.
Minimizing a sum can conceal a large cost borne by a few coordinates,
while minimizing only the maximum ignores how many coordinates incur
costs near that maximum. Ordered norms express preferences about this
entire distribution. Azar, Epstein, Richter, and Woeginger gave a
simultaneous $2$-approximation for all $\ell_q$ norms in offline
restricted-assignment scheduling~\cite{AERW04}.
Related questions have been studied through approximate majorization
and simultaneous optimization~\cite{GM06},
and through fair online load balancing~\cite{BN13}. Here we optimize
a specified norm; requiring a single solution to approximate every
norm simultaneously is a different, stronger requirement.

The same motivation extends beyond scheduling. Ordered clustering
interpolates between minimizing total connection distance and the
largest connection distance~\cite{CS18,CS19}; general norm objectives
also admit parameterized approximation schemes in several metric
settings~\cite{ABB23}. Chen, Li, Rabani, and Zhang developed a
general reduction from offline symmetric-norm minimization to
optimization with logarithmically many budget constraints, with
applications to covering and other combinatorial
problems~\cite{CLRZ25}. In fair facility location, norms of group
distances express different tradeoffs between aggregate access cost and
the burden on the worst-served group~\cite{GMS23}. Norm objectives
similarly measure the distribution of faults in caching and
paging~\cite{MS15,CHKV23,GKP25}.
Patton, Russo, and Singla introduced submodular norms and showed that every symmetric norm admits a logarithmic-factor approximation by such a norm. Their framework yields logarithmic guarantees for online facility location and the adaptivity gap of stochastic probing under symmetric norms~\cite{PRS23}.

\paragraph{Stochastic loads.}
Uncertainty in job sizes has also motivated norm objectives in
offline stochastic scheduling, where processing-time distributions
are given in advance. Gupta, Kumar, Nagarajan, and Shen studied
stochastic makespan and $\ell_q$ load balancing on unrelated
machines~\cite{GKNS18}; Molinaro obtained a constant approximation
for stochastic $\ell_q$ load balancing~\cite{Mol19}.
Ibrahimpur and Swamy developed a framework for stochastic
minimum-norm optimization~\cite{IS20}, and subsequently obtained
an $O(\log\log M)$ simultaneous approximation for all symmetric
norms on identical machines via vector scheduling~\cite{IS22}.

\paragraph{Broader online frameworks.}
Our problem also belongs to the broader study of online optimization
with nonlinear costs. Online set cover~\cite{AAA03} and the online
primal--dual framework~\cite{BN09} provided tools for covering and
packing, with extensions to mixed packing and
covering~\cite{ABFP13}, convex objectives~\cite{ABC16}, and sums
of $\ell_q$ norms~\cite{NS20}. Scheduling with machine-activation
costs is another related generalization~\cite{LK11,ABFP13}.
Deng, Li, and Rabani studied offline generalized unrelated-machine
scheduling, in which each machine uses a norm to aggregate its
assigned jobs and an outer norm aggregates the machine
costs~\cite{DLR23}. Kesselheim, Molinaro, Patton, and Singla developed integral online
algorithms for generalized scheduling with symmetric inner and
outer norms, and for set cover with $p$-bounded convex objectives,
by reducing to online packing and bypassing fractional
relaxations~\cite{KMPS25}. Their framework also handles disjoint
compositions of norms.
Our load-choice guarantee applies to a symmetric norm of
additively accumulated load vectors; it does not automatically
extend to their generalized scheduling model, which allows
nonlinear aggregation within each machine.

These developments extend online norm minimization to broader
classes of monotone norms beyond the symmetric case.
More recently, the posterior-matching framework~\cite{KMPS26}
uses minimax and martingale inequalities to give a common approach
to several online problems. For fractional load balancing, it yields
logarithmic bounds for special norm families and an $O(\log^2 M)$
bound for arbitrary symmetric norms. Its posterior-sampling
extension also recovers an $O(p)$ guarantee for integral load
balancing with $p$-supermodular norms, and hence an $O(\log^2 M)$
guarantee for arbitrary symmetric norms via the approximations
of~\cite{KMS24}.
Our work complements this direction: despite these broader advances, tight competitive guarantees remained unresolved even for the symmetric objectives considered here.

\subsection{Organization}
\label{sec:organization}

Section~\ref{sec:unrelated-ub} proves the unrelated-machine upper
bound. Section~\ref{sec:related-ub} gives the related-machine
algorithm, and Section~\ref{sec:related-lb} proves the lower bound.

%% file: unrelated-ub-working.tex
\section{Upper Bound for Unrelated Machines}
\label{sec:unrelated-ub}

In this section we work in the unrelated-machine model of Section~\ref{sec:problem}, with objective $\Psi$ and offline optimum $\OPT$ as defined there, to prove the following theorem.

\begin{theorem}%
\label{unrel:thm:main}
For every monotone symmetric norm $\Psi$, there is a deterministic online algorithm on $M$ unrelated machines that is $20\ln(2M)$-competitive. %
\end{theorem}

\paragraph{Simplifying Assumption.}
For now, assume the offline optimum is known and positive.
By scaling all processing times, we may assume w.l.o.g. that $\OPT=1$. Throughout this section, all processing
times and loads refer to this scaled instance.
We use $x$ for an arbitrary load vector and $L$ for the vector
maintained by the algorithm. An optimal load vector $z=L^*$ has
$\Psi(z)=1$; the analysis only needs an offline assignment with
$\Psi(z)\le1$.
We restore the general scale and remove knowledge of the optimum
in Appendix~\ref{unrel:sec:doubling}.

\subsection{The potential and the online algorithm}
\label{unrel:sec:potential}

We first derive lower and upper bounds on the symmetric norm using
its values on flat vectors. These values also determine the load
transformation and the potential used by our algorithm.

\subsubsection{Bounding the symmetric norm using flat vectors}
\label{unrel:sec:profile}

For $k\in\{0,\ldots,M\}$, let $\one_k\in\R^M$ denote the vector
whose first $k$ coordinates are $1$ and whose remaining coordinates
are $0$. We call these \emph{flat vectors}. Define
\[
 \varphi(k)=\Psi(\one_k).
\]
Extend $\varphi$ by linear interpolation between consecutive integers, giving a continuous function on $[0,M]$. In particular, \( \varphi(s)=s\varphi(1)
\)
when $s \in [0, 1]$.

A nonnegative vector dominates, coordinatewise, its $k$th largest
coordinate times a flat vector supported on its $k$ largest
coordinates, giving a lower bound on its norm.
For the upper bound, we sort the coordinates and write the resulting
vector as a sum of scaled flat vectors. The triangle inequality
bounds its norm by the sum of the norms of these vectors.

\begin{lemma}%
\label{unrel:lem:profile}
For $x\in\R_{\ge0}^M$, let $x_k^\downarrow$ be its $k$th largest coordinate and $N_x(t)=|\{i:x_i>t\}|$. Then
\begin{equation}
 \max_{k\in[M]} x_k^\downarrow\varphi(k)
 \;\le\;\Psi(x)\;\le\;
 \int_0^\infty \varphi(N_x(t))\,dt.
 \label{unrel:eq:normbounds}
\end{equation}
\end{lemma}

\begin{proof}
By symmetry, assume without loss of generality that
$x_1\ge x_2\ge\cdots\ge x_M\ge0$, so $x_k^\downarrow=x_k$.
For every $k$, the vector $x$ dominates $x_k\one_k$ coordinatewise.
Monotonicity and homogeneity therefore give
$x_k\varphi(k)\le\Psi(x)$.
Taking the maximum proves the lower bound in \eqref{unrel:eq:normbounds}.

For the upper bound, set $x_{M+1}=0$ and write
\[
 x=\sum_{k=1}^M(x_k-x_{k+1})\one_k
  =\int_0^\infty\one_{N_x(t)}\,dt.
\]
The coefficients are nonnegative because $x$ is sorted.
The triangle inequality and positive homogeneity give
\[
 \Psi(x)\le\sum_{k=1}^M(x_k-x_{k+1})\varphi(k)
 =\int_0^\infty\varphi(N_x(t))\,dt,
\]
proving the upper bound in \eqref{unrel:eq:normbounds}.

\end{proof}

\begin{lemma}
    \label{unrel:lem:profile-2}
    The function $\varphi(s)$ is nondecreasing on $[0,M]$, and $\varphi(s)/s$ is nonincreasing on $(0,M]$.
\end{lemma}
\begin{proof}
    Monotonicity gives
$\varphi(k)\le\varphi(k+1)$.
For integers $1\le k\le \ell\le M$, average the indicator vectors of
all $k$-element subsets of $[\ell]$. Their average is
$(k/\ell)\one_\ell$.
Applying $\Psi$ to the summation giving this average, convexity and symmetry imply
\( \frac{k}{\ell}\varphi(\ell)\le\varphi(k).
\)
Thus $\varphi(k)/k$ is nonincreasing for $k=1,\ldots,M$.

On $s\in[k,k+1]$, for $1\le k<M$, write
\[
 \varphi(s)=\alpha_k s+\beta_k,\qquad
 \alpha_k=\varphi(k+1)-\varphi(k)\ge0,\qquad
 \beta_k=(k+1)\varphi(k)-k\varphi(k+1)\ge0.
\]
Hence $\varphi(s)/s=\alpha_k+\beta_k/s$ is nonincreasing
on each interval. For $0<s\le1$, we have $\varphi(s)=s\varphi(1)$, so
$\varphi(s)/s=\varphi(1)$ is constant. Since $\varphi(s)/s$
is continuous for $s>0$ and nonincreasing on each interval,
it is nonincreasing on all of $(0,M]$.
\end{proof}

\subsubsection{The potential and greedy rule}

We first state the transformation and illustrate its behavior;
Section~\ref{unrel:sec:scalar-proof} derives this choice from the
growth bound needed in the analysis.
Define the load transform $h:[0,\infty)\to[0,\infty)$ by the following
differential equation:
\begin{equation}
 h(0)=0,\qquad
 h'(t)=c\,\varphi(r(t)),\qquad
 r(t)=M\exp(-h(t)),
 \qquad c=\ln(3/2).
 \label{unrel:eq:ode}
\end{equation}
Write $g(t)=\exp(h(t))$ for one machine's penalty.
Here $r(t) =M/g(t)$, and $\varphi(r(t))$ is evaluated using
the piecewise-linear extension of $\varphi$. The separable potential is
\begin{equation}
 \Phi(x)=\sum_{i=1}^M g(x_i).
 \label{unrel:eq:Phi}
\end{equation}
Here $x\in\R_{\ge0}^M$. Note that $g(0)=1$ and $\Phi(0)=M$.
The functions $h$ and $g$ depend only on the norm and $M$.

\begin{onlinealgorithm}[Potential greedy for the normalized instance]
\label{unrel:alg:greedy}
Precompute $\varphi$ and $h$, and initialize $L=0$.
When job $j$ arrives, choose
\begin{equation}
 i_j\in\argmin_{i\in[M]}
 \left\{g(L_i+p_{ji})-g(L_i)\right\}.
 \label{unrel:eq:greedy}
\end{equation}
Break ties by the smallest index. Assign the entire job to $i_j$
and increase $L_{i_j}$ by $p_{j,i_j}$.
\end{onlinealgorithm}

We can show that the penalty $g$ is convex.
Consequently, the potential
cost of a fixed load increment is nondecreasing in the starting load.

\begin{lemma}[Convexity and relative growth]
\label{unrel:lem:convex}
The transform $h$ is increasing and concave, while its exponential
$t\mapsto\exp(h(t))$ is convex.
Consequently, for any $b\ge0$, the increment
$\exp(h(L+b))-\exp(h(L))$ is nondecreasing in $L\ge0$.
\end{lemma}

The proof is given in Appendix~\ref{unrel:app:convex}.

\subsubsection{What the transform does for a \texorpdfstring{top-$K$}{top-K} norm}

We take a short detour to provide intuition behind the transformation using the top-$K$ norm. The reader may choose to skip ahead to Section~\ref{unrel:sec:comparison}.

Consider $\Psi(x)=\Top_K(x)$, the sum of the $K$ largest loads, for a fixed $K\in[M]$. 
For $K<M$, directly using this objective as a potential creates a difficulty: the set of $K$ largest coordinates changes as jobs arrive. 
A coordinate strictly below the cutoff has zero marginal cost until it reaches the cutoff. 
Thus the objective does not supply a fixed, independent penalty for each machine.

The potential $\Phi$ replaces this changing cutoff by the same increasing convex penalty $g$ on every machine. 
Every positive load increment has positive potential cost, and the cost of a fixed increment does not decrease as the machine's load grows.
The function $\varphi$ depends on $K$ as follows:
\[
 \varphi(s)=\min\{s,K\},\qquad
 g'(t)=c\,g(t)\varphi(M/g(t))
      =c\min\{K g(t),M\}.
\]
Consequently, writing $\tau_K=\ln(M/K)/(cK)$,
\begin{equation}
 g(t)=
 \begin{cases}
  \exp(cKt),&0\le t\le\tau_K,\\
  M/K+cM(t-\tau_K),&t\ge\tau_K.
 \end{cases}
 \label{unrel:eq:topK-penalty}
\end{equation}
The top-$K$ objective conflates widely varying degrees of load concentration:
one machine with load $1$ and $K$ machines with load $1/K$ both
have objective value $1$, with all remaining loads zero.
If we used $g(t)=e^{cKt}$ for all $t$, the corresponding
values of $\Phi-M$ would be, respectively,
\[
 (3/2)^K-1
 \qquad\text{and}\qquad
 K\bigl((3/2)-1\bigr)=K/2.
\]
Thus, as $K$ grows, $\Phi-M$ grows exponentially for the
concentrated configuration but only linearly for the spread-out
configuration even though they have the same objective value.
Although spreading load encourages balance, this extreme
preference can be costly on unrelated machines, where doing so
may require assigning jobs to machines with much longer
processing times.
 Thus, although increasing marginal
penalties encourage useful load balancing, allowing those penalties
to grow indefinitely can put too much emphasis on avoiding
concentration.

Our penalty grows exponentially at small loads and then continues
linearly. The transition has a useful pricing interpretation:
$M=\Phi(0)$ is the initial total potential, and $K$ machines each
contributing $M/K$ together contribute an amount equal to this
baseline. We use $M/K$ as the benchmark at which a machine becomes
fully priced. Below it, the marginal price $g'(t)=cK g(t)$ grows
exponentially, increasing the pressure to spread additional load.
Once the penalty reaches $M/K$, the marginal price stays at $cM$.
Such machines therefore have the same maximum price per additional
unit of load, while machines below the threshold have smaller
prices. This threshold does not identify the $K$ largest loads. 
It is just based on the initial potential $M$, which we use
in the analysis.
This pricing rule also explains the two extreme cases. For makespan
($K=1$), we obtain the classical exponential penalty $e^{ct}$ until
it reaches $M$. Our construction then switches to a linear tail,
although the tail is unnecessary for the makespan guarantee: the
exponential penalty could continue indefinitely.
For total load ($K=M$), the threshold is already
$1=g(0)$, so the penalty is $g(t)=1+cMt$ from the start and the
greedy rule simply chooses a machine with minimum processing time.

For any symmetric norm, the penalty eventually becomes linear:
once $g(t)\ge M$, the identity $\varphi(s)=s\varphi(1)$ on $[0,1]$
gives the constant slope $g'(t)=cM\varphi(1)$.

\subsection{The telescoping comparison and rank-dependent growth}
\label{unrel:sec:comparison}
\label{unrel:sec:two}

We apply the usual telescoping argument to our potential
$\Phi(x)=\sum_i e^{h(x_i)}$. If $h$ were the identity function,
$h(t)=t$, this would be the standard exponential potential
$\sum_i e^{x_i}$, and the calculation below would recover its
usual greedy comparison. Our transformation changes the penalty
on each load while preserving the convexity needed for this argument,
as established in Lemma~\ref{unrel:lem:convex}.

\begin{lemma}[Greedy telescoping comparison]
\label{unrel:lem:greedy-comparison}
Let $L$ be the final normalized load vector produced by
Algorithm~\ref{unrel:alg:greedy}, and let $z$ be the normalized load
vector of any fixed integral offline assignment of the same jobs. Then
\begin{equation}
 \underbrace{\Phi(L)-M}_{\text{increase from the algorithm's assignments}}
 \le
 \underbrace{\Phi(L+z)-\Phi(L)}_{\text{increase from adding the offline loads}}.
 \label{unrel:eq:greedy-comparison}
\end{equation}
\end{lemma}

\begin{proof}
Let $L^{(j)}$ be the algorithm's load after job $j$, with
$L^{(0)}=0$ and $L^{(N)}=L$. If the offline assignment places job $j$
on machine $i_j^*$, its load increment is
$v_j^*=p_{j,i_j^*}e_{i_j^*}$, where $e_{i_j^*}$ is the unit vector for machine $i_j^*$. Write
\[
 z^{(0)}=0,\qquad z^{(j)}=\sum_{t\le j}v_t^*,\qquad z^{(N)}=z.
\]
Write $v_{j,i}^*$ for coordinate $i$ of $v_j^*$.
The machine used for job $j$ by the offline assignment is an available
option when the algorithm chooses. Expanding the potential and
applying greediness gives
\[
 \begin{aligned}
 \Phi(L)-M
 &=\sum_{j=1}^N\sum_{i=1}^M
      \left[e^{h(L_i^{(j)})}-e^{h(L_i^{(j-1)})}\right]\\
 &\le\sum_{j=1}^N\sum_{i=1}^M
      \left[e^{h(L_i^{(j-1)}+v_{j,i}^*)}
                  -e^{h(L_i^{(j-1)})}\right].
 \end{aligned}
\]
For a fixed nonnegative increment, convexity of $g=e^h$ makes its cost nondecreasing in the starting load. 
Since $L_i^{(j-1)}\le L_i+z_i^{(j-1)}$, we can increase each starting load. 
Using $z_i^{(j)}=z_i^{(j-1)}+v_{j,i}^*$, shifting our interval of width $v_{j,i}^*$ to the right by $L_i+z_i^{(j-1)}-L_i^{(j-1)}$ gives
\[
 \begin{aligned}
 \Phi(L)-M
 &\le\sum_{j=1}^N\sum_{i=1}^M
       \left[e^{h(L_i+z_i^{(j)})}
                    -e^{h(L_i+z_i^{(j-1)})}\right]\\
 &=\sum_{i=1}^M
       \left[e^{h(L_i+z_i)}-e^{h(L_i)}\right]\\
 &=\Phi(L+z)-\Phi(L).
 \end{aligned}
\]
\end{proof}

Ideally, adding the offline loads would increase the potential by
at most half its current value, i.e., $\Phi(L+z)-\Phi(L)\le\frac12\Phi(L)$; the preceding inequality would
then give $\Phi(L)\le2M$. For general symmetric norms, we allow an
additional contribution depending on each offline load's rank.
Summing these contributions will cost only a harmonic factor.
We next state the bound for one load increment. 

\begin{lemma}[A rank-dependent increment bound]
\label{unrel:lem:scalar}
If $k\in[M]$ and scalars $L,b\ge0$ satisfy $b\varphi(k)\le1$ , then
\begin{equation}
 g(L+b)-g(L)
 \le\frac12\max\left\{g(L),\frac Mk\right\}.
 \label{unrel:eq:scalar}
\end{equation}
\end{lemma}

We defer the proof of Lemma~\ref{unrel:lem:scalar} to
Section~\ref{unrel:sec:scalar-proof}. Assuming the lemma for now,
we first bound the final potential and then translate this into
a bound on the original norm.

\subsubsection{Closing the telescoping argument}
\label{unrel:sec:close-telescope}

To bound the potential of Algorithm~\ref{unrel:alg:greedy}'s final solution, we only need to control the potential increase caused by an
offline load vector $z$ satisfying $\Psi(z)\le1$. This condition
restricts the possible increments: by
Lemma~\ref{unrel:lem:profile},
\[
 z_k^\downarrow\varphi(k)\le\Psi(z)\le1,
 \qquad\text{so}\qquad
 z_k^\downarrow\le\frac1{\varphi(k)}
 \quad(k\in[M]).
\]

Order the machines by decreasing offline load, breaking ties
arbitrarily. If machine $i$ has rank $k$, its offline load
$b=z_i=z_k^\downarrow$ therefore satisfies the hypothesis
$b\varphi(k)\le1$ of Lemma~\ref{unrel:lem:scalar}.
These ranks depend only on the offline loads, not on the
algorithm's loads.
Applying the lemma to each machine and summing gives the
following bound, where $H_M=\sum_{k=1}^M1/k$ is the $M$th
harmonic number.

\begin{corollary}[Adding a load vector of norm at most one]
\label{unrel:cor:increment}
For $L,z\in\R_{\ge0}^M$ with $\Psi(z)\le1$,
\begin{equation}
 \Phi(L+z)-\Phi(L)
 \le\frac12\Phi(L)+\frac M2(H_M-1).
 \label{unrel:eq:increment}
\end{equation}
\end{corollary}

\begin{proof}
Choose a permutation $\pi$ with $z_{\pi(k)}=z_k^\downarrow$.
For each $k$, the lower bound in Lemma~\ref{unrel:lem:profile} gives
$z_{\pi(k)}\varphi(k)\le1$. Apply Lemma~\ref{unrel:lem:scalar}
with base load $L_{\pi(k)}$ and increment $b=z_{\pi(k)}$, then
sum over all machines:
\[
 \begin{aligned}
 \Phi(L+z)-\Phi(L)
 &=\sum_{k=1}^M
       \Big[g(L_{\pi(k)}+z_{\pi(k)})-g(L_{\pi(k)})\Big]\\
 &\le\frac12\sum_{k=1}^M
       \max\{g(L_{\pi(k)}),M/k\}\\
 &\le\frac12\sum_{k=1}^M
       \bigl(g(L_{\pi(k)})+M/k-1\bigr)\\
 &=\frac12\Phi(L)+\frac M2(H_M-1).
 \end{aligned}
\]
The second inequality uses $\max\{u,v\}\le u+v-1$ for $u,v\ge1$;
here $g(L_{\pi(k)})\ge1$ and $M/k\ge1$.
\end{proof}

\begin{lemma}[Bounding the potential]
\label{unrel:lem:potential-bound}
If the jobs admit an integral assignment of norm at most $1$, then
the greedy algorithm's final load vector $L$ satisfies
\begin{equation}
 \Phi(L)\le M(1+H_M).
 \label{unrel:eq:potential-total}
\end{equation}
\end{lemma}

\begin{proof}
Let $z$ be the load vector of such an offline assignment, so
$\Psi(z)\le1$.
Lemma~\ref{unrel:lem:greedy-comparison} and
Corollary~\ref{unrel:cor:increment} give
\[
 \Phi(L)-M
 \le\Phi(L+z)-\Phi(L)
 \le\frac12\Phi(L)+\frac M2(H_M-1).
\]
Rearranging terms proves the lemma.
\end{proof}

We next translate this into an
$O(\log(2M))$ bound on the original norm, then prove the scalar
estimate used above.

\subsubsection{Recovering the original norm from the potential}

To convert the potential bound into a bound on $\Psi(L)$, we use
the upper bound in Lemma~\ref{unrel:lem:profile}.
We upper-bound $\Psi(x)$ in terms of $\Phi(x)$ as follows.

\begin{lemma}[Recovering the objective]
\label{unrel:lem:recover}
For every $x\in\R_{\ge0}^M$,
\begin{equation}
 \Psi(x)\le
 \frac1c\left(\ln M+\frac{\Phi(x)-M}{M}\right).
 \label{unrel:eq:recover}
\end{equation}
\end{lemma}

\begin{proof}
Let $A(v)=|\{i:h(x_i)>v\}|$ count the machines whose transformed
loads exceed $v\ge0$. We split the calculation at $v=\ln M$,
where the reference value $M\exp(-v)$ reaches $1$; below this value,
$\varphi(s)=s\varphi(1)$. This separates the bound into an additive
$\ln M$ and a term proportional to $\Phi(x)-M$.
Set $v=h(t)$. Since $h$ is strictly increasing, $N_x(t)=A(v)$,
and the defining equation for $h$ gives
\[
 \frac{dv}{dt}=h'(t)=c\,\varphi(M\exp(-v)).
\]
Thus the upper bound in Lemma~\ref{unrel:lem:profile} becomes
\[
 \Psi(x)\le
 \frac1c\int_0^\infty
 \frac{\varphi(A(v))}
 {\varphi(M\exp(-v))}\,dv.
\]
For $0\le v\le\ln M$, set $s=M\exp(-v)$.
By Lemma~\ref{unrel:lem:profile-2}, if $A(v)\le s$, monotonicity
gives $\varphi(A(v))\le\varphi(s)$. If $A(v)>s$, the
decreasing-ratio property gives
$\varphi(A(v))/A(v)\le\varphi(s)/s$. Thus
\[
 \frac{\varphi(A(v))}{\varphi(M\exp(-v))}
 =\frac{\varphi(A(v))}{\varphi(s)}
 \le\max\{1,A(v)/s\}
 \le1+\frac{\exp(v)A(v)}M.
\]
For $v\ge\ln M$, put $s=M\exp(-v)\le1$.
If $A(v)=0$, then $\varphi(A(v))=0$. Otherwise $A(v)\ge1$,
so Lemma~\ref{unrel:lem:profile-2} gives
$\varphi(A(v))/A(v)\le\varphi(1)$.
Hence $\varphi(A(v))\le A(v)\varphi(1)$ in both cases.
Since $\varphi(s)=s\varphi(1)$, we obtain
\[
 \frac{\varphi(A(v))}{\varphi(M\exp(-v))}
 =\frac{\varphi(A(v))}{M\exp(-v)\varphi(1)}
 \le\frac{\exp(v)A(v)}M.
\]
Finally, coordinate $i$ is counted in $A(v)$ exactly when
$0\le v<h(x_i)$, so
\[
 \begin{aligned}
 \int_0^\infty \exp(v)A(v)\,dv
 &=\sum_i\int_0^{h(x_i)}\exp(v)\,dv\\
 &=\sum_i\bigl(\exp(h(x_i))-1\bigr)=\Phi(x)-M.
 \end{aligned}
\]
Combining these estimates gives
\[
 c\Psi(x)
 \le\int_0^{\ln M}1\,dv
    +\frac1M\int_0^\infty\exp(v)A(v)\,dv
 =\ln M+\frac{\Phi(x)-M}{M},
\]
which proves the lemma.
\end{proof}

\begin{proof}[Proof of Theorem~\ref{unrel:thm:main} assuming known $\OPT=1$]
Combining Lemmas~\ref{unrel:lem:potential-bound}
and~\ref{unrel:lem:recover} gives
\[
 \Psi(L)\le\frac1c\left(\ln M+\frac{\Phi(L)-M}{M}\right)
 \le\frac{\ln M+H_M}{c}
 =O(\log M),
\]
where $H_M\le1+\ln M$ and $c=\ln(3/2)$.
Since $\OPT=1$, this gives a logarithmic competitive ratio under our
normalization, assuming Lemma~\ref{unrel:lem:scalar}, which we prove
next.
\end{proof}

Appendix~\ref{unrel:sec:doubling} removes knowledge of the
optimum and establishes the stated bound for arbitrary instances.

\subsubsection{Designing the transformation: proof of Lemma~\ref{unrel:lem:scalar}}
\label{unrel:sec:scalar-proof}

Recall from Section~\ref{unrel:sec:close-telescope} that an offline
load of rank $k$ is at most $1/\varphi(k)$. We now use this bound
to derive slope constraints on $h$ and show how satisfying them
for all ranks leads to our transformation. %

\paragraph{The rank-dependent allowance.}
The threshold $M/k$ supplies the allowance needed for small penalties: 
above it we charge the increment to the current penalty; 
below it we charge the increment to the threshold.
Its scale is measured against the baseline $\Phi(0)=M$: $k$ penalties of size $M/k$ together contribute $M$.
As the preceding sum~(\ref{unrel:eq:increment}) shows, these allowances contribute a harmonic term.

To choose $h$, first consider a penalty $g(L)\ge M/k$ and an
increment $0\le b\le1/\varphi(k)$.
We aim to show $g(L+b)-g(L)\le g(L)/2$, or equivalently,
$g(L+b)\le(3/2)g(L)$. Since $g=\exp(h)$, this amounts to
\[
 \frac{g(L+b)}{g(L)}
 =\exp\bigl(h(L+b)-h(L)\bigr)\le\frac32
 \quad\Longleftrightarrow\quad
 h(L+b)-h(L)\le\ln(3/2)=c.
\]
It is enough to keep $h'(t)\le c\varphi(k)$ throughout
$[L,L+b]$, because then
\[
 \begin{aligned}
 h(L+b)-h(L)
 &=\int_L^{L+b}h'(t)\,dt\\
 &\le c\,b\varphi(k)\le c.
 \end{aligned}
\]

The same transformation $h$ must satisfy
$h'(t)\le c\varphi(k)$ \emph{simultaneously for every rank} $k$
such that $g(t)\ge M/k$.
Since $\varphi$ is nondecreasing, the smallest rank $k$
with $k\ge M/u$ gives the strongest bound
$h'(t)\le c\varphi(k)$, where $u = g(t)$. This motivates
\[
 h'(t)=c\varphi(M/u)=c\varphi(M\exp(-h(t))).
\]

For penalties below $M/k$, convexity lets us compare the cost of
an increment with its cost at the threshold. The bound at the
threshold therefore handles small penalties as well. We now verify
these two cases formally.

\begin{proof}[Proof of Lemma~\ref{unrel:lem:scalar}]
Fix $k\in[M]$ and $L,b\ge0$ with $b\varphi(k)\le1$.

\noindent\textbf{Large penalties: $g(L)\ge M/k$.}
Since $g$ is increasing, for every $t\in[L,L+b]$,
\[
 r(t)=\frac{M}{g(t)}\le\frac{M}{g(L)}\le k,
 \qquad h'(t)=c\varphi(r(t))\le c\varphi(k).
\]
Hence $h(L+b)-h(L)\le cb\varphi(k)\le c$, and
\[
 g(L+b)-g(L)
 =g(L)\bigl(e^{h(L+b)-h(L)}-1\bigr)
 \le(e^c-1)g(L)=\frac12g(L).
\]

\noindent\textbf{Small penalties: $g(L)<M/k$.}
Let $t_k$ be the unique load satisfying $g(t_k)=M/k$, so $L<t_k$.
By Lemma~\ref{unrel:lem:convex}, a fixed increment has nondecreasing
cost in its starting load. Applying the large-penalty case at $t_k$
gives
\[
 g(L+b)-g(L)
 \le g(t_k+b)-g(t_k)
 \le\frac12g(t_k)=\frac{M}{2k}.
\]
Together, the two cases prove \eqref{unrel:eq:scalar}.
\end{proof}

This proves the remaining scalar bound and completes the analysis
under the assumption that $\OPT=1$ is known.

\paragraph{Extension and tightness.}
The same algorithm and analysis apply when each job offers a choice
of nonnegative load vectors; see Appendix~\ref{unrel:sec:vector-options}.
The logarithmic dependence on $M$ is optimal over the class of
symmetric norms, even for randomized algorithms, by the classical
$\Omega(\log M)$ lower bound for makespan~\cite{ANR95}.

%% file: related-ub-working.tex
\section{Upper Bound for Related Machines}
\label{sec:related-ub}

We work in the related-machine model to prove the following theorem. %

\begin{theorem}\label{relub:thm:main}
For every monotone symmetric norm $\Psi$, there is a deterministic
$O(\sqrt{\log M})$-competitive online algorithm for minimizing
$\Psi$ of the loads on $M$ related machines.
Given a polynomial-time ball-optimization oracle for $\Psi$ (defined below),
the algorithm can be implemented in polynomial time, including
preprocessing.
\end{theorem}

The proof has three components, each with its own guarantee.
\begin{enumerate}
\item \emph{Norm-independent reduction.} We reduce integral scheduling to a restricted
fractional problem on $r=O(\log M)$ machine groups. The restriction
is that the $t$-th job of a size class may use only groups containing
at most $t$ machines, with its assigned fraction distributed uniformly
within each group (Definition~\ref{relub:def:restricted}). The grouping,
eligibility rule, and rounding are independent of $\Psi$ and together
lose only a constant for every symmetric norm. It therefore suffices
to design a competitive online algorithm for this restricted fractional
problem under the induced group norm $\widetilde\Psi$.
\item \emph{Norm approximation.} 
Uniform assignment within each group represents the remaining objective
$\widetilde\Psi$ on $r$ group coordinates.
We approximate $\widetilde\Psi$ by a fixed weighted Euclidean norm $Q$ satisfying $\widetilde\Psi\le Q\le D\widetilde\Psi$ on $\R^r$, with $D=O(\sqrt r)$. 
This replaces the objective while retaining each job's eligibility constraints for both the online algorithm and the offline fractional benchmark. 
The approximating norm $Q$ is computed before any jobs arrive.
\item \emph{Fractional greedy.} 
We apply the fractional marginal-cost greedy algorithm of
Gupta, Krishnaswamy, and Pruhs~\cite{GKP12}. The algorithm minimizes the increase of $Q^2$ over each arriving
job's eligible groups and achieves competitive ratio 2 when evaluated according to $Q$.
For completeness, we give a short analysis
for the restricted problem.

\end{enumerate}
These losses multiply to give
$O(1)\cdot D\cdot2=O(\sqrt{\log M})$.
All norm-dependent preprocessing is performed before any jobs arrive.
For its efficient implementation, we use the deterministic
constant-factor \emph{ball-optimization oracle} used by
Chakrabarty and Swamy~\cite{CS19}, which approximately maximizes any given
nonnegative linear objective over $\{x\ge0:\Psi(x)\le1\}$.
Under this oracle assumption, the coefficients of $Q$ can be
computed in polynomial time with distortion $D=O(\sqrt r)$;
Appendix~\ref{relub:app:preprocessing} gives the details.
The subsequent online algorithm uses only these fixed coefficients
and the eligibility constraints, with polynomial computation per
arrival and no further norm-oracle calls.

Section~\ref{relub:sec:model} establishes the reduction to restricted
fractional group scheduling, including the offline comparison and
online integral rounding. Section~\ref{relub:sec:algorithm} constructs
the weighted Euclidean approximation and proves the fractional
greedy guarantee. Section~\ref{relub:sec:main-proof} combines these
ingredients to prove Theorem~\ref{relub:thm:main}.

\paragraph{Extension to signed vectors.}
We do not assume invariance under individual coordinate sign changes.
Since load vectors are nonnegative, we may replace $\Psi$ by
$\Psi_{\mathrm{abs}}(x):=\Psi(|x|)$ without changing the scheduling
objective. This extension is a norm: positive definiteness and
absolute homogeneity are immediate, and
\[
 \Psi_{\mathrm{abs}}(x+y)=\Psi(|x+y|)
 \le\Psi(|x|+|y|)
 \le\Psi(|x|)+\Psi(|y|)
 =\Psi_{\mathrm{abs}}(x)+\Psi_{\mathrm{abs}}(y).
\]
The first inequality uses the assumed monotonicity; the second uses
the triangle inequality. In this section and
Appendix~\ref{relub:app:preprocessing}, we retain the notation $\Psi$
for this extension. %

\subsection{Reduction to restricted fractional assignment}
\label{relub:sec:model}

We first work with \emph{dyadic machine groups} $G_0,\ldots,G_{r-1}$, with
\[
 m_0=1,\qquad m_g=2^{g-1}\quad(1\le g<r),
 \qquad s_0\ge s_1\ge\ldots\ge s_{r-1}>0.
\]
For each group index $g\in\{0,\ldots,r-1\}$, the group $G_g$
contains $m_g$ machines, all of speed $s_g$.
Thus $M=2^{r-1}$. The speeds need not decrease geometrically. Let
\[
 M_{\le g}=\sum_{h\le g}m_h=2^g
\]
denote the cumulative number of machines contained by $G_0,\ldots,G_g$.
The product $m_gs_g$ is the amount of work that raises the
average load of group $G_g$ by one.

\begin{lemma}[Reduction to dyadic groups]\label{relub:lem:machines}
If a deterministic online algorithm is $c$-competitive for every
monotone symmetric norm on dyadic machine groups, then there is a deterministic
$2c$-competitive algorithm for every monotone symmetric norm on arbitrary
related machines. The transformation and the map back to the original
machines are fixed before any jobs arrive.
\end{lemma}

The construction groups machines by their ranks in the speed ordering;
its proof is deferred to Appendix~\ref{relub:app:machines}. Throughout the
main argument, job sizes are assumed to be powers of two, $p_j=2^b$, $b\in\mathbb Z$.  %
Jobs of the same size form a \emph{size class}.
Rounding arbitrary sizes upward to powers of two and running the
algorithm on those sizes loses at most a factor of two: actual
loads are no larger than the rounded loads, while the rounded
offline optimum is at most twice the original one.

\subsubsection{A fixed norm on fractional group loads}

A fractional assignment of work to a group is interpreted as uniform assignment of the work over that group. 
Assigning a fraction $x$ of a size-$p$ job to $G_g$ gives each of its $m_g$ machines a fraction $x/m_g$ of the
job, increasing each machine's load by $px/(m_gs_g)$. We therefore
record just one fractional load per group .

For a group-load vector $z\in\R^r$, repeat its coordinates according
to the group counts $1,1,2,4,\ldots$:
\begin{equation}\label{relub:eq:group-norm}
 \widetilde\Psi(z)
 =\Psi\bigl(z_0,\ z_1,\
             \underbrace{z_2,z_2}_{2},\
             \underbrace{z_3,z_3,z_3,z_3}_{4},\ \ldots\bigr).
\end{equation}
Each coordinate $z_g$ is repeated $m_g$ times, for $0 \leq g < r$.
Thus $\widetilde\Psi$ is the original norm evaluated on uniform
loads within each group, expressed using $r$ group coordinates.
It is fixed by $\Psi$ and the group counts, independently of the
jobs and current loads. 
Although actual loads are nonnegative, we define $\widetilde\Psi$ on all of $\R^r$ using the sign-invariant extension of $\Psi$ defined above. 
The induced group norm is monotone and satisfies $\widetilde\Psi(z)=\widetilde\Psi(|z|)$, but need not be invariant under group permutations . 
Exchanging the loads of two groups can change its value because the groups may contain
different numbers of machines. This explicit
$r$-dimensional representation lets us apply John's Theorem (given in Theorem~\ref{relub:thm:john}) %
in Section~\ref{relub:sec:algorithm}. %

\subsubsection{The restricted fractional assignment}
\label{relub:sec:restricted}

\begin{definition}[Restricted fractional assignment]
\label{relub:def:restricted}
Number the jobs in arrival order. For a job $j$ of size $p_j$, let
$t_j=|\{h\le j:p_h=p_j\}|$ be its position within its size class,
including the current arrival. Its \emph{eligible groups} are those
$G_g$ whose indices belong to $E_{t_j}$, where
\begin{equation}\label{relub:eq:eligibility}
 E_t=\{g:m_g\le t\}.
\end{equation}
A \emph{restricted fractional assignment} chooses fractions
$x_{jg}$ satisfying, for every job $j$,
\[
 x_{jg}\ge0,\qquad \sum_gx_{jg}=1,\qquad
 x_{jg}=0\quad(g\notin E_{t_j}).
\]
Within $G_g$, the fraction $x_{jg}$ is distributed uniformly:
each machine receives a fraction $x_{jg}/m_g$ of job~$j$.
\end{definition}

The online algorithm chooses these fractions on arrival and never
revises them. Our final benchmark is the \emph{unrestricted integral
offline optimum} $\OPT$. For the analysis, we introduce an
intermediate offline fractional problem with the same eligibility
restrictions as the online  algorithm. Lemma~\ref{relub:lem:offline}
will show that this restricted problem has a solution of cost at
most $2\OPT$, so the restriction costs only a constant factor in
our comparison with the original optimum.

Eligibility depends \emph{only on the input sequence and the group
counts, not on assignment decisions}. In the restricted problem,
even an offline assignment uses each job's original class position
$t_j$; later arrivals do not enlarge an earlier job's eligible set.
For example, a group with four machines becomes eligible for a specific size class from the
fourth job of a that class onward. 
The first three jobs of that
size cannot use it in the restricted problem, and jobs of other
sizes do not affect this count.

The sets $E_t$ are prefixes of the group indices and grow with $t$.
The dyadic counts give the important inequality
\begin{equation}\label{relub:eq:eligible-count}
 \sum_{g\in E_t}m_g\le2t.
\end{equation}
For a restricted fractional assignment, let $X_{p,g}$ be the
fractional number of jobs of size class $p$ received by group $G_g$,
and let $A_g$ be its average load. Formally,
\begin{equation}\label{relub:eq:XA}
 X_{p,g}=\sum_{j:p_j=p}x_{jg},
 \qquad
 A_g=\frac{\sum_j p_jx_{jg}}{m_gs_g}
     =\frac{\sum_p pX_{p,g}}{m_gs_g}.
\end{equation}
Thus $A_g$ is the processing-time load on every machine in
$G_g$ under the uniform fractional assignment, and its objective value
is $\widetilde\Psi(A)$.

Unrestricted fractional assignment can spread a single job across many
machines and substantially underestimate the cost of an integral assignment.
For example, spreading one unit job uniformly over $M$ identical
unit-speed machines gives fractional $\ell_2$ cost $1/\sqrt M$,
whereas every integral assignment has cost one.
Eligibility prevents amortized dilution: 
the first job of a class can use only singleton groups, and a group of size $m_g$ becomes eligible only after $m_g$ jobs of that class have arrived.
Intuitively, if $t$ jobs of size $p$ arrive, then only a small fraction of that $tp$ work can be assigned to a set of machines such that each machine receives a small fraction of $p$ .

The next two lemmas show that the restricted fractional problem
captures the original integral problem within constant factors.
First, Lemma~\ref{relub:lem:offline} shows that the restriction is affordable:
there is a restricted offline fractional assignment whose cost is at most
twice the integral offline optimum. 
Second, Lemma~\ref{relub:lem:rounding}
shows that any online restricted fractional assignment can be
converted into an immediate, irrevocable integral assignment,
increasing the norm cost by at most a factor of three. 
Thus we can
optimize over restricted fractional assignments and recover an
integral schedule with only a constant loss. 
We give both proofs
and the rounding procedure below.

\subsubsection{Imposing the restriction offline}
\label{relub:sec:offline}

We show that imposing eligibility increases the offline cost by at most
a factor of two. Starting from an integral reference schedule, sort its
machine loads in nonincreasing order and average them over the blocks corresponding
to the machine groups. Our aim is to assign all jobs fractionally while
respecting eligibility and keeping each group's load at most twice its
block average. Sorting and block averaging do not increase the symmetric
norm, so meeting these load allowances gives the desired guarantee.

\begin{lemma}[Offline cost of eligibility]\label{relub:lem:offline}
For every integral reference schedule with load vector $L^*$, there
exists a restricted fractional assignment
(Definition~\ref{relub:def:restricted}) whose final group loads $A^*$ satisfy
\[
 \widetilde\Psi(A^*)\le2\Psi(L^*).
\]
\end{lemma}

\begin{proof}
Let $\lambda_i^*$ be the $i$-th largest coordinate of $L^*$,
so $\lambda^*=(L^*)^\downarrow$, and define
\[
 \tau_g^*=\frac{1}{m_g}
       \sum_{i=M_{<g}+1}^{M_{\le g}}\lambda_i^*,
 \qquad M_{<g}=\sum_{h<g}m_h.
\]
Thus $\tau_g^*$ averages the sorted reference loads over a
consecutive block of $m_g$ entries. Replacing each entry in a
block by its average gives a uniform convex combination of all
permutations of that block.
Thus convexity and symmetry of
$\Psi$ give
\begin{equation}\label{relub:eq:tau-norm}
 \widetilde\Psi(\tau^*)\le\Psi(\lambda^*)=\Psi(L^*).
\end{equation}
It therefore suffices to construct a restricted fractional assignment
with $A_g^*\le2\tau_g^*$ for every $g$. Equivalently, group $G_g$
may receive at most $2m_gs_g\tau_g^*$ units of work.

A \emph{prefix of machine groups} means the first $g+1$ groups
$G_0,\ldots,G_g$ in the ordering from fastest to slowest.
Here ``prefix'' refers to this ordering of machine groups, not to
the arrival order of jobs. A job is \emph{forced to stay} in these
groups if none of the groups outside them is eligible for that job.
Let $W_g$ be the total size of all such jobs. Our central claim is
that \emph{every prefix of machine groups has enough capacity for
all jobs forced to stay in it}:
\[
 \underbrace{W_g}_{\substack{\text{work forced into}\\G_0,\ldots,G_g}}
 \le
 \underbrace{2\sum_{h\le g}m_hs_h\tau_h^*}_{\substack{\text{allowed work capacity}\\\text{of these groups}}}
 \qquad\text{for every }g.
\]
These inequalities suffice because every job's eligible groups form
a prefix of the machine groups: assign jobs with fewer eligible
groups first, splitting each job among the remaining capacities in its
eligible groups. The claim ensures that there is always enough room.

To prove the claim when $g<r-1$, let $T=M_{\le g}$ be the total
number of machines in $G_0,\ldots,G_g$. There are $g+1$ groups
but $T$ machines in them. The dyadic group counts give
$T=m_{g+1}$, so the next group $G_{g+1}$ becomes eligible at the $T$-th arrival
of each size class. Thus jobs forced to stay in $G_0,\ldots,G_g$
have class positions less than $T$, giving fewer than $T$ jobs
of each size. \emph{Power-of-two sizes let us bound their total work by
twice the total size of the $T$ largest jobs in the entire input.}
Any $T$ jobs occupy at most $T$ machines in the reference schedule;
pairing the $T$ fastest speeds with the $T$ largest reference loads
therefore bounds their work. We now make these two bounds precise.

Fix $g<r-1$ and let $T=M_{\le g}=m_{g+1}$. Let $P_T$ be the
total size of the $T$ largest jobs in the entire input, padding
with zero-size jobs if there are fewer than $T$ jobs. In the
reference schedule, these jobs occupy at most $T$ machines, and
their total work is at most the full work assigned to those machines.
Sorting the selected speeds and loads separately can only increase
their scalar product. The $i$-th largest selected speed is at most
the $i$-th largest speed overall, and the $i$-th largest selected
load is at most $\lambda_i^*$. \emph{The $T$ fastest machines are precisely
those in $G_0,\ldots,G_g$}, so
\begin{equation}\label{relub:eq:top-work}
 P_T\le\sum_{h\le g}s_h
          \sum_{i=M_{<h}+1}^{M_{\le h}}\lambda_i^*
     =\sum_{h\le g}m_hs_h\tau_h^*.
\end{equation}

Now consider the jobs forced to stay in $G_0,\ldots,G_g$, whose
total work is $W_g$. Each has class position less than $T$.
For each $u\in\{1,\ldots,T\}$, collect the $u$-th job of each
size class among these forced jobs, and let $q_u$ be the largest
size in this collection, or zero if it is empty. The sizes in a
collection are distinct powers of two, so their sum is at most
$2q_u$. If $q_u>0$, the input contains at least $u$ jobs of size
$q_u$; hence $q_u$ is at most the $u$-th largest job size in the
entire input. Summing over $u$ gives
$W_g\le2\sum_{u=1}^T q_u\le2P_T$.
Together with~\eqref{relub:eq:top-work}, this proves
\begin{equation}\label{relub:eq:prefix-capacity}
 W_g\le2P_T\le2\sum_{h\le g}m_hs_h\tau_h^*.
\end{equation}
For $g=r-1$, all groups are included and $W_{r-1}$ is the total
work of all jobs. Sorting all reference loads against the
nonincreasing machine speeds gives
$W_{r-1}\le\sum_hm_hs_h\tau_h^*$, so the doubled capacities also
suffice in this case.

Assign jobs offline in nondecreasing order of their largest
eligible group index. When processing a job whose largest eligible
group is $G_g$, all earlier jobs have been placed in
$G_0,\ldots,G_g$. Their total work together with the current job
is at most $W_g$, which is at most the capacity of these groups.
Thus the current job fits in their remaining capacity. Split it
among these groups, distributing each group's fraction uniformly
within that group. %
This constructs a restricted fractional assignment with
$A_g^*\le2\tau_g^*$ for every $g$. Monotonicity, homogeneity,
and~\eqref{relub:eq:tau-norm} then give
\[
 \widetilde\Psi(A^*)\le2\widetilde\Psi(\tau^*)\le2\Psi(L^*).
\]
\end{proof}

\subsubsection{Online rounding}
\label{relub:sec:quotas}

\begin{lemma}[Online rounding]\label{relub:lem:rounding}
Any online restricted fractional assignment can be rounded immediately and irrevocably so that, at every input prefix, each actual machine in $G_g$ has load at most $3A_g$.
Consequently, its integral load vector satisfies $\Psi(L)\le3\widetilde\Psi(A)$.
\end{lemma}

Before proving Lemma~\ref{relub:lem:rounding}, we first specify its rounding procedure.
It applies to any online fractional assignment satisfying Definition~\ref{relub:def:restricted}. 
After each fractional update, it assigns the current job integrally before the next job arrives.
The procedure uses only cumulative fractional counts and the occupancy of reserved slots.
It does not depend on the norm or on the rule used to choose the fractions.

For each size class $p$ and group $G_g$, let $I_{p,g}$ count jobs of size $p$ already integrally assigned to that group, initially zero. 
After the current job has been processed fractionally, update its size class's integer quotas
\begin{equation}\label{relub:eq:quota}
 C_{p,g}=m_g\left\lfloor\frac{3X_{p,g}}{m_g}\right\rfloor.
\end{equation}
Here $X_{p,g}/m_g$ is the average fractional number of size-$p$ jobs per machine in $G_g$. 
Note that we multiply this average by three \emph{before} rounding down.
The meaning of this quantity is that we reserve $\lfloor3X_{p,g}/m_g\rfloor$ slots on \emph{each machine}, each slot permitting one job of size $p$.
Whenever this floor increases by one, we open a new slot on each machine in the group. 
Slots for different size classes are kept separately, and an occupied slot is never reused.

Choose a group $G_g$ satisfying $I_{p,g}<C_{p,g}$, using a fixed deterministic group order. 
In that group, fill an unused size-$p$ slot created at the earliest time and assign the whole job to its machine using a fixed machine order.
Increment $I_{p,g}$. 
Lemma~\ref{relub:lem:rounding} shows that an unused slot always exists. 
Each integral assignment is immediate and irrevocable.

\begin{figure}[htbp]
\centering
\begin{tikzpicture}[
  font=\sffamily\footnotesize,
  emptyslot/.style={draw=blue!65!black, fill=blue!3,
    dashed, line width=.7pt},
  filledslot/.style={draw=orange!80!black, fill=orange!35,
    line width=.7pt},
  machine/.style={draw=black!65, fill=black!7,
    rounded corners=2pt, line width=.6pt},
  arrow/.style={-{Latex[length=2.3mm]}, line width=.8pt}
]
\node[font=\small] at (6.75,5.1)
  {One eligible group $G_g$ with $m_g=4$ machines};
\node[font=\sffamily\small\bfseries] at (2.85,4.45)
  {Before the fractional update};
\node[font=\sffamily\small\bfseries] at (10.65,4.45)
  {After opening slots and placing the job};
\node at (2.85,3.65) {
  $X_{p,g}=1,\qquad C_{p,g}=4\lfloor3/4\rfloor=0$
};
\node at (10.65,3.65) {
  $X_{p,g}=3/2,\qquad C_{p,g}=4\lfloor9/8\rfloor=4$
};
\node[text=black!65] at (2.85,2.3) {No size-$p$ slots yet};
\node[text=blue!65!black] at (10.65,3)
  {One new size-$p$ slot on every machine};

\foreach \panelShift in {0,7.8} {
  \begin{scope}[xshift=\panelShift cm]
    \foreach \machineX in {.75,2.15,3.55,4.95} {
      \draw[machine] (\machineX-.45,.25) rectangle (\machineX+.45,1.2);
      \draw[black!45] (\machineX-.27,.92) -- (\machineX+.27,.92);
      \draw[black!45] (\machineX-.27,.71) -- (\machineX+.27,.71);
      \fill[black!55] (\machineX+.25,.44) circle (.04);
    }
    \node[text=black!65] at (2.85,-.15) {Four machines of speed $s_g$};
  \end{scope}
}
\begin{scope}[xshift=7.8cm]
  \foreach \machineX in {.75,2.15,3.55,4.95} {
    \draw[blue!45!black] (\machineX,1.2) -- (\machineX,1.8);
    \draw[emptyslot] (\machineX-.45,1.8) rectangle (\machineX+.45,2.5);
  }
  \draw[filledslot] (.3,1.8) rectangle (1.2,2.5);
  \node at (.75,2.15) {$p$};
\end{scope}
\node[align=center, text width=1.8cm] at (6.65,3)
  {Assign fraction\\$x_{jg}=1/2$\\to this group};
\draw[arrow] (5.85,2.15) -- (7.45,2.15);
\node[align=center, text width=1.8cm] at (6.65,1.45)
  {Quota increases\\by $m_g=4$};
\node at (2.85,-.72) {$I_{p,g}=0$};
\node at (10.65,-.72) {$I_{p,g}=1$: three slots remain empty};

\draw[emptyslot] (3.5,-1.5) rectangle (3.85,-1.2);
\node[anchor=west] at (3.95,-1.35) {unused reserved slot};
\draw[filledslot] (8.2,-1.5) rectangle (8.55,-1.2);
\node[anchor=west] at (8.65,-1.35) {current job};
\end{tikzpicture}
\caption{A quota increase opens one slot per machine. The current
job contributes fraction $1/2$ to $G_g$, raising $X_{p,g}$ from
$1$ to $3/2$ and opening four slots, one on each machine.
The figure shows the job filling a newly opened slot, but it need
not do so: it may instead use an older unused size-$p$ slot,
possibly in another group. Other size classes are omitted.}
\label{relub:fig:rounding-quota}
\end{figure}
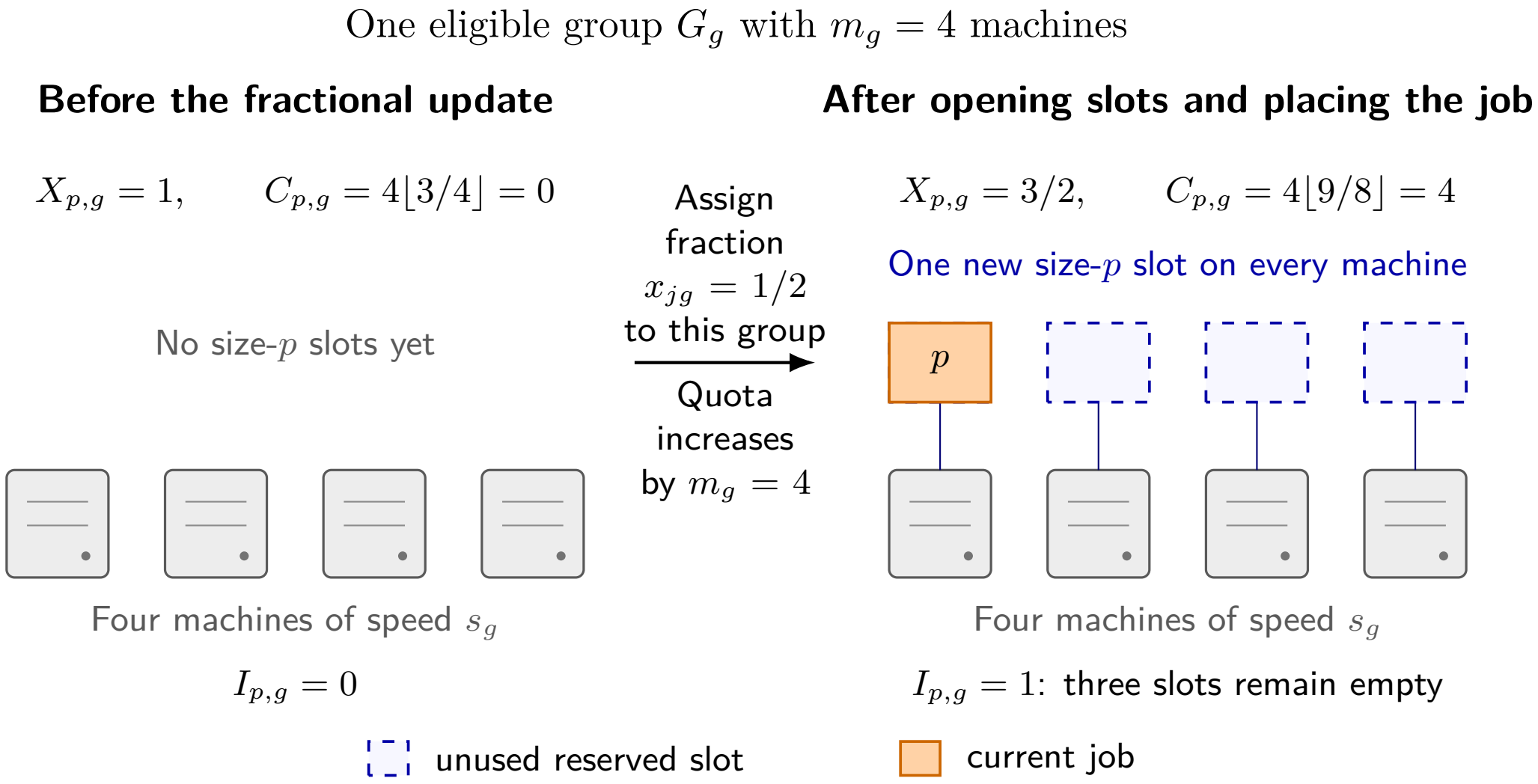

Eligibility prevents a size class from being spread too thinly:
after $t$ size-$p$ jobs, at most $2t$ machines are eligible
by~\eqref{relub:eq:eligible-count}. Tripling the fractional counts
gives $3t$ slots before rounding down; losing less than one slot
per machine leaves at least $t$ whole slots. These accommodate all
$t$ jobs, even if some groups' fractional counts are too small to
open any slots. All opened slots belong to currently eligible groups.
Figure~\ref{relub:fig:rounding-quota} illustrates how slots are opened.

\begin{proof}[Proof of Lemma~\ref{relub:lem:rounding}]
After the $t$-th size-$p$ job is fractionally assigned,
$\sum_gX_{p,g}=t$. Earlier eligible sets were contained in $E_t$,
so $X_{p,g}=0$ outside $E_t$. By~\eqref{relub:eq:eligible-count},
\begin{equation}\label{relub:eq:quota-exists}
 \sum_gC_{p,g}
 \ge3\sum_gX_{p,g}-\sum_{g\in E_t}m_g
 \ge3t-2t=t.
\end{equation}
These quotas count all size-$p$ slots opened so far. Only $t-1$
size-$p$ jobs have been placed, each occupying one slot, so at
least one slot is still unused.
This proves that every job can be assigned immediately.

Fix any input prefix and any machine $i$ in $G_g$. For each size
$p$, this machine has exactly $\lfloor3X_{p,g}/m_g\rfloor$ slots,
so it has received at most that many size-$p$ jobs. Summing over
size classes gives
\begin{equation}\label{relub:eq:slot-load}
 L_i\le\sum_p\frac{p}{s_g}
           \left\lfloor\frac{3X_{p,g}}{m_g}\right\rfloor
     \le3\sum_p\frac{pX_{p,g}}{m_gs_g}=3A_g.
\end{equation}
Thus even filling every reserved slot would give load at most
$3A_g$ on each machine. Monotonicity and~\eqref{relub:eq:group-norm}
imply $\Psi(L)\le3\widetilde\Psi(A)$.
\end{proof}

\begin{corollary}[A norm-independent transfer]\label{relub:cor:transfer}
A $c$-competitive algorithm for the restricted fractional problem under $\widetilde\Psi$ gives a $6c$-competitive integral algorithm under $\Psi$
on dyadic groups with power-of-two job sizes.
\end{corollary}

Indeed, the restricted fractional optimum is at most $2\OPT$ by Lemma~\ref{relub:lem:offline}, and rounding loses at most another factor of three.

\subsection{Norm approximation and fractional greedy}
\label{relub:sec:algorithm}

The norm-independent reduction in Section~\ref{relub:sec:model} postpones the task of designing a competitive online fractional algorithm for eligible group assignments under $\widetilde\Psi$. 
We now address this through a weighted Euclidean approximation and fractional greedy approach.
For the approximation, we use the centrally symmetric form of John's theorem; see~\cite[Sections 3--4]{HowardJohn} or~\cite{Ball92}.

\begin{restatable}[John's ellipsoid theorem, centrally symmetric case]{theorem}{johnellipsoid}
\label{relub:thm:john}
Let $K\subseteq\R^r$ be a compact convex set with nonempty interior
and $K=-K$. There is a unique ellipsoid $E$ of maximum volume
contained in $K$. Its center is the origin, and
\[
 E\subseteq K\subseteq\sqrt r\,E,
 \qquad \sqrt r\,E=\{\sqrt r\,z:z\in E\}.
\]
\end{restatable}

Apply the theorem to the unit ball of $\widetilde\Psi$. The extension
above makes this ball invariant under individual coordinate sign
changes. This invariance and uniqueness of the ellipsoid make
its axes align with the group coordinates. If its semiaxis in
coordinate $g$ has length $t_g$, set $\alpha_g=t_g^{-2}$. The two
inclusions in the theorem give
\begin{equation}\label{relub:eq:Q}
 \widetilde\Psi(z)\le Q(z):=\left(\sum_g\alpha_g z_g^2\right)^{1/2}
       \le D \widetilde\Psi(z)\qquad(z\in\R^r),
\end{equation}
with $D=\sqrt r$. Using the ball-optimization oracle,
Appendix~\ref{relub:app:preprocessing}
computes rational coefficients in polynomial time with
$D=O(\sqrt r)$. The algorithm works with any fixed positive
coefficients satisfying~\eqref{relub:eq:Q}.
The coefficients depend only on $\Psi$ and the group counts, not
on numerical speeds, jobs, or current loads. The vector being
measured changes over time; the approximate norm $Q$ does not.

With $Q$ fixed, the reduction in Section~\ref{relub:sec:model}
allows us to focus on fractional assignments satisfying the
eligibility constraints in~\eqref{relub:eq:eligibility}.
\emph{The offline fractional benchmark obeys the same restrictions}:
Lemma~\ref{relub:lem:offline} shows that its cost under
$\widetilde\Psi$ is at most $2\OPT$.
We use the following fractional greedy rule.

Initialize $A=0$. When job $j$ of size $p_j$ arrives, recall that
$t_j$ counts the jobs of size $p_j$ received so far, including job $j$.
Thus $j$ indexes all arrivals, whereas $t_j$ is the position within
this size class. Its feasible fractional load increments form the
convex set
\begin{equation}\label{relub:eq:job-feasible}
 \mathcal D_j=\left\{\delta\in\R_{\ge0}^r:
       \sum_g m_gs_g\delta_g=p_j,\quad
       \delta_g=0\text{ for }g\notin E_{t_j}\right\}.
\end{equation}
This set is known on arrival and does not depend on earlier
assignment decisions. Choose a fractional load increment $\delta$ solving
\begin{equation}\label{relub:eq:greedy}
 \min_{\delta\in\mathcal D_j} Q(A+\delta)^2.
\end{equation}
Set $x_{jg}=m_gs_g\delta_g/p_j$, update $X_{p_j,g}$ by $x_{jg}$,
and replace $A$ by $A+\delta$. This is ordinary quadratic water
filling: distribute the work among eligible groups to minimize the
resulting weighted sum of squared group loads. The marginal cost
per unit of raw work assigned to $G_g$ is
\[
 \frac{2\alpha_g A_g}{m_gs_g}.
\]
Equivalently, send successive infinitesimal amounts of work to
eligible groups with minimum current marginal cost, equalizing
these costs as their loads increase.

The following guarantee is a specialization of~\cite{GKP12}
to weighted quadratic costs. We include a short proof
for completeness.

\begin{lemma}[Weighted fractional greedy]\label{relub:lem:greedy-interface}
For fixed positive coefficients $\alpha_g$, start with $A=0$ and
fractionally assign each arriving job to minimize the resulting
value of $Q(A)^2$ over its eligible groups, as specified
in~\eqref{relub:eq:greedy}. At every finite stopping time, the resulting
vector satisfies
\[
 Q(A)\le2Q(A^*)
\]
for every offline fractional assignment $A^*$ respecting the same
job eligibility sets.
\end{lemma}

\begin{proof}%
The objective minimized by the fractional algorithm is
$Q(A)^2=\sum_g\alpha_g A_g^2$.

Write $A^{j-1}$ and $A^j$ for the online vectors before and after
job $j$, and $\delta^j=A^j-A^{j-1}$. Let $o^j$ be the
same job's increment in the offline fractional assignment. These
two increments lie in the same convex set $\mathcal D_j$
from~\eqref{relub:eq:job-feasible}, because both assignments must respect
the job's original eligible set. In particular, the entire segment
between them is feasible for the current greedy minimization.
Convexity, followed by the first-order optimality condition for
the greedy minimizer, gives
\begin{align*}
 Q(A^j)^2-Q(A^{j-1})^2
 &\le\langle\nabla(Q^2)(A^j),\delta^j\rangle\\
 &\le\langle\nabla(Q^2)(A^j),o^j\rangle.
\end{align*}
For completeness, the second inequality follows by differentiating
at zero along the feasible segment from $\delta^j$ toward
$o^j$: a minimum has a nonnegative directional derivative.

Let $A$ now denote the final online vector. The gradient has
coordinates $2\alpha_g A_g$, which never decrease along the online
run. Since every $o^j$ is nonnegative and $Q(0)^2=0$,
telescoping gives
\begin{align*}
 Q(A)^2
 &\le\sum_j\langle\nabla(Q^2)(A^j),o^j\rangle\\
 &\le\langle\nabla(Q^2)(A),A^*\rangle
   =2\sum_g\alpha_g A_gA_g^*
 \le2Q(A)Q(A^*).
\end{align*}
The last inequality is Cauchy--Schwarz applied to
$(\sqrt{\alpha_g}A_g)_g$ and $(\sqrt{\alpha_g}A_g^*)_g$.
If $Q(A)>0$, divide by it; otherwise, the conclusion is immediate.
\end{proof}

\subsection{Putting the three components together}
\label{relub:sec:main-proof}

\begin{proof}[Proof of Theorem~\ref{relub:thm:main}]
First consider dyadic machine groups and power-of-two job sizes.
Let $L^*$ be an optimal integral load vector, so $\Psi(L^*)=\OPT$.
Lemma~\ref{relub:lem:offline} supplies a restricted fractional assignment
with group loads $A^*$ satisfying $\widetilde\Psi(A^*)\le2\OPT$.
Choose the fixed approximation $Q$ from~\eqref{relub:eq:Q}, with
$D=O(\sqrt r)$, and run the fractional greedy algorithm.
Lemma~\ref{relub:lem:greedy-interface} gives $Q(A)\le2Q(A^*)$ for its
final group loads $A$. Applying the online rounding procedure
from Section~\ref{relub:sec:quotas}, Lemma~\ref{relub:lem:rounding} gives
\begin{equation}\label{relub:eq:competitive-chain}
 \Psi(L)
  \underset{\text{Lemma~\ref{relub:lem:rounding}}}{\le}
   3\widetilde\Psi(A)
  \underset{\eqref{relub:eq:Q}}{\le}3Q(A)
  \underset{\text{Lemma~\ref{relub:lem:greedy-interface}}}{\le}
   6Q(A^*)
  \underset{\eqref{relub:eq:Q}}{\le}6D\widetilde\Psi(A^*)
  \underset{\text{Lemma~\ref{relub:lem:offline}}}{\le}12D\OPT.
\end{equation}
Thus the three components give ratio $12D$ on this instance class.

For arbitrary related machines and job sizes, apply the machine
reduction of Lemma~\ref{relub:lem:machines} and round job sizes upward
to powers of two as described in Section~\ref{relub:sec:model}. Each
reduction loses at most a factor of two, and the machine reduction
produces $r=1+\lfloor\log_2 M\rfloor$ groups. The resulting ratio is
at most $48D=O(\sqrt{\log M})$. The preprocessing depends only on
the given norm and machines, and every fractional update and
integral placement is performed online with fixed tie rules.
The algorithm is therefore deterministic and needs no knowledge
of $\OPT$. With a polynomial-time ball-optimization oracle,
Proposition~\ref{relub:prop:preprocessing} computes rational
coefficients in polynomial time. Each fractional update is a
quadratic water-filling computation, and the quota rule implements
integral placement in polynomial time. This also proves the
computational claim.
\end{proof}

\begin{remark}
    We note that for $\Psi=\ell_2$, we have $\widetilde\Psi=Q$ with
$\alpha_g=m_g$, so this argument already gives a constant competitive ratio.
\end{remark}

%% file: related-lb-working.tex
\section{Lower Bound for Related Machines}
\label{sec:related-lb}

In this section, we prove the following theorem regarding the related-machine model with a monotone symmetric norm objective.

\begin{theorem}\label{rellb:thm:main}
For arbitrarily large $M$, there exist $M$ related machines and a
monotone symmetric norm $\Psi$ such that every randomized online
algorithm has competitive ratio at least
$\Omega((\log M/\log\log M)^\alpha)$ for minimizing $\Psi$ of the
machine loads, where $\alpha=\log_4(3/2)\approx0.2925$.
\end{theorem}

We prove the lower bound in two steps. 
First, we construct a recursive allocation game with $d$ levels in which each request asks the algorithm to distribute one unit among a specified set of coordinates. 
At each level, a random request sequence makes part of the earlier online cost add to the cost of new requests.
The offline optimum, knowing the sequence in advance, places the earlier allocations so that the two costs appear in different terms of a maximum, which therefore remains constant between levels. 
A recursively defined norm amplifies this gap, giving expected online cost at least $(3/2)^d$ and offline cost $1$ on $4^d$ coordinates. 
We then turn each coordinate into a machine group and each request into a batch of jobs. 
Carefully chosen group sizes and speeds make assigning substantial volume outside the corresponding groups expensive, while a symmetric objective built from scaled top-$k$ norms preserves the gap up to constant factors. 
Relating the recursion depth to the total number of machines gives the stated lower bound.

\subsection{A Recursive Allocation Game}\label{sec:lbgame}

The allocation game is defined as follows. 
Let $\Omega_d = [4]^d$ for $d\geq1$ where $\Omega_0$ contains only one element denoted by $\varepsilon$ and $R_d=4^d$.
An allocation is an element of $\R_{\ge0}^{\Omega_d}\cong\R_{\ge0}^{R_d}$. %
We define a monotone (not necessarily symmetric) norm $F_d:\mathbb{R}^{\Omega_d}\to\mathbb{R}$ which evaluates the cost of such an allocation.
Each request is a subset of $\Omega_d$ that arrives online and different requests are disjoint. 
Upon the arrival of a request over a set of coordinates
$S\subseteq\Omega_d$,  the algorithm
computes an allocation $z\in\R_{\ge0}^{\Omega_d}$, irrevocably fractionally
allocating one unit among the elements in $S$.

We define the structure of allocations and $F_d$ as follows.
At depth $d=0$, we have a scalar $z\ge0$ representing an allocation
to the unique element of $\Omega_0$, and define $F_0(z)=z$.
For signed inputs, extend this definition as $F_0(z)=|z|$. %
For $d \geq 1$, partition the $R_d$ coordinates of $z\in\R^{\Omega_d}\cong\R^{R_d}$ into four blocks of $R_{d-1}$ coordinates denoted by $z = (z^{(1)}, z^{(2)}, z^{(3)}, z^{(4)}) \in \R^{\Omega_d}$ %
where $z^{(a)} \in \R^{\Omega_{d-1}}$ for $a \in [4]$.
Then, we define the norm $F_d$ recursively:
\begin{equation}\label{rellb:lb:eq:recursive-norm}
 F_d(z)=\max\left\{
 F_{d-1}(z^{(1)})+F_{d-1}(z^{(3)}),\quad
 F_{d-1}(z^{(2)})+F_{d-1}(z^{(4)})\right\}.
\end{equation}

Next, we define the structure of the requests.
Each request is represented by an element of
$\{\{1,2\},\{3\},\{4\}\}^d$.
A request $(A_1,\ldots,A_d)$ specifies the subset
$A_1\times\cdots\times A_d\subseteq\Omega_d$.
There are \(3^d\) possible requests and their corresponding subsets partition \(\Omega_d\).

We now recursively specify a probability distribution over fixed-length
ordered sequences of requests.
Let $\+D_d$ denote a probability distribution on ordered sequences of
$2^d$ requests, each represented by an element of
$\{\{1,2\},\{3\},\{4\}\}^d$.
The distribution $\+D_0$ consists of the single-request sequence
$(\{\varepsilon\})$.
For $d\ge1$, independently sample $I,J\sim\+D_{d-1}$ and a uniformly
random $K\in\{1,2\}$.
To construct the element sampled from $\+D_d$, first replace each request $S$ in $I$ by
$\{1,2\}\times S$ and concatenate the resulting elements in order.
Then, replace each request $S$ in $J$ by
$\{K+2\}\times S$ and concatenate the resulting elements in order onto the other sequence we just formed.
This defines the input sequence independently of any algorithm's decisions.

\smallskip

\begin{figure}[H]
    \centering
    \resizebox{\linewidth}{!}{%
        \input{fig/LB-1}%
    }
    \caption{
    The four requests and their allocations for the depth-two realization
    $I=(\{1,2\},\{3\})$, $J=(\{1,2\},\{4\})$, and $K=2$.
    Each color identifies one request, and each top panel shows only
    that request's allocation. The bottom panels compare the final
    uniform online allocation, of cost $9/4$, with an offline optimum
    of cost $1$. 
    Uniform splitting illustrates a symmetric online choice
    when future requests are unknown; offline knows the full sequence.
    The lower bound in Lemma~\ref{rellb:lem:LB-aux-online} applies to arbitrary
    online allocations and does not assume equal splitting.
    Cell $(i,j)$ contains the allocation made to entry $j$ of the top recursive level's $z^{(i)}$. %
    }
    \label{rellb:fig:LB-1}
\end{figure}
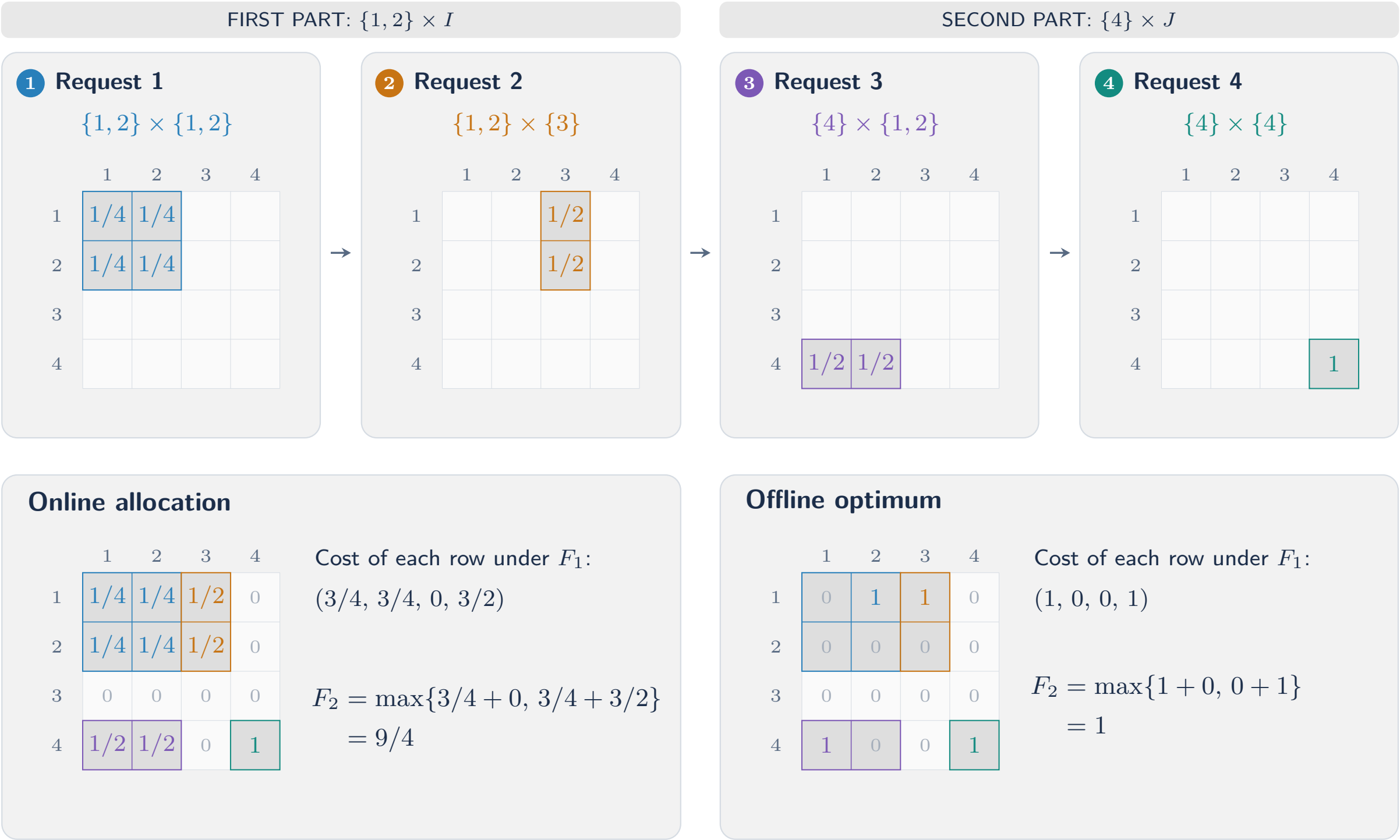

Consider any randomized online algorithm processing this game's requests.
The requests are revealed to the algorithm one at a time.
For each request $\{1,2\}\times S$ in the first part, the algorithm
must distribute one unit between the elements in $\{1\}\times S$ and $\{2\}\times S$.
For each request $\{K+2\}\times S$ in the second part, it must
allocate one unit within $\{K+2\}\times S$.
Figure~\ref{rellb:fig:LB-1} illustrates the requests and allocations
for one realization at depth $d=2$.

For each individual request, we can represent its allocation on a
depth-$d$ coordinate tree whose leaves are indexed by $\Omega_d$.
Starting with one unit at the root, each internal node splits the amount it receives among its children specified by the request.
The allocation to each leaf is the product of the fractions along its root-to-leaf path, and these leaf allocations sum to one.
The algorithm knows the entire current request when choosing these fractions. 
Each allocation is irrevocable and must be completed
before the next request is revealed.

Suppose we let $P_0=\{1,2\}, P_1=\{3\},P_2 = \{4\}$ and denote requests by
\(S = P_{u_1}\times\cdots\times P_{u_d}\)
where $u_i \in \{0,1,2\}$ for $i \in [d]$.
Then we define a lexicographic ordering on requests by $(u_1, \dots, u_d)$.

\smallskip
\noindent
\textbf{Illustration.} 
We illustrate the allocation game for $d = 1, 2$. 
For $d = 1$, the problem has $4$ coordinates and  $F_1(z) = \max\{z_1 + z_3, z_2 + z_4\}$. 
We trivially ``sample'' $I,J\sim\+D_0$ to get $I=J=(\{\varepsilon\})$.
These samples generate the requests $\{1,2\}$ and $\{K+2\}$,
respectively.
So the first request is $\{1, 2\}$, where we can allocate one unit among $z_1$ and $z_2$. 
The second request is either $\{3\}$ or $\{4\}$ with half probability, where we have to assign the one unit to the received coordinate. 
For any algorithm, if we denote the first allocation by $z_1 = a, z_2 = b$, where $a + b = 1$, the algorithm's expected cost $\mathbb{E}[F_1(z)]$ is exactly
\[\frac{1}{2}F_1(a,b,1,0) + \frac{1}{2}F_1(a,b,0,1) = \frac{1}{2}(a+1) + \frac{1}{2}(b+1) = \frac{3}{2}.\]
For the offline optimum, we can make the allocations $ (0,1,1,0)$ and $(1,0,0,1)$ for the requests $\{1,2\}, \{3\}$ and $\{1,2\}, \{4\}$, respectively, using foreknowledge of $K$. 
Thus, the offline optimum costs only $1$.

\begin{figure}[H]
    \centering
    \includegraphics[width=0.85\linewidth]{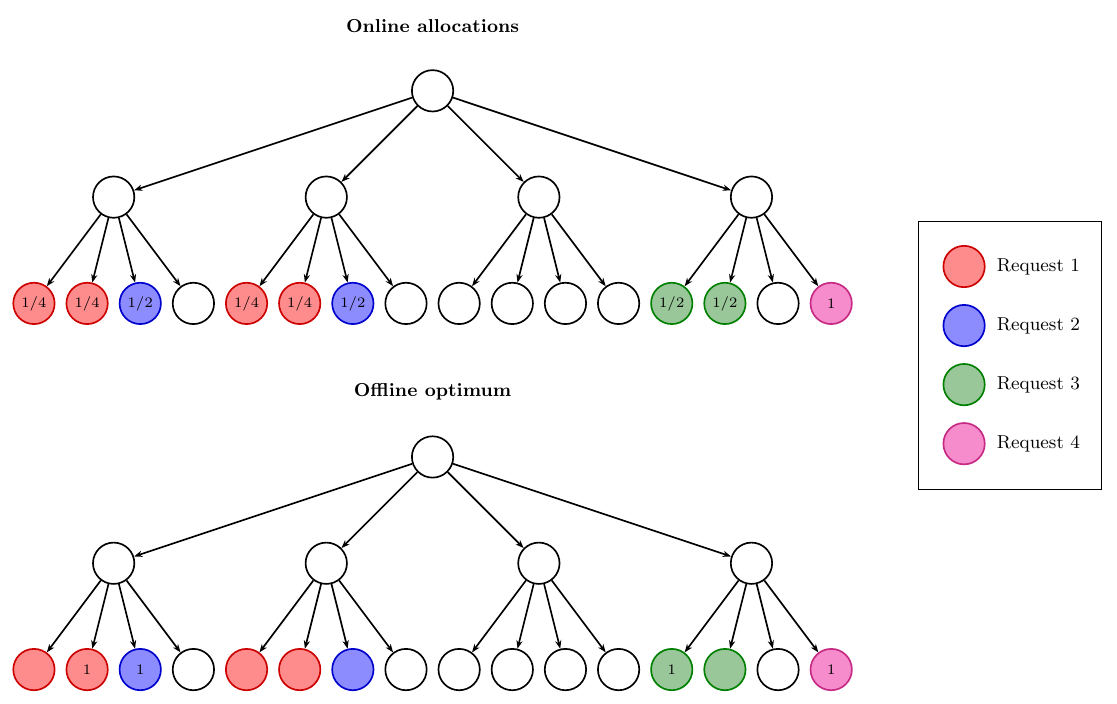}

\caption{
A depiction of the four requests (color-coded), the corresponding online allocations (top), and an offline optimum (bottom).
In the top tree, the $i$th child of the root corresponds to $z^{(i)}$, and its $j$th child displays the online allocation $z^{(i)}_j$.
In both trees, the indices $(i,j)$ along a root-to-leaf path identify the corresponding coordinate in $\Omega_2$.
}    \label{fig:lbtree}
\end{figure}

For $d = 2$, we are making allocations on $\Omega_2$ and $F_2(z) = \max\{ F_1(z^{(1)}) + F_1(z^{(3)}), F_1(z^{(2)}) + F_1(z^{(4)})\}$ where each $z^{(a)} \in \R^{\Omega_1}\cong\R^4$ for $a \in [4]$. 
Now, we describe allocations of the online algorithm and the offline optimum for a sequence of requests using 
Figures~\ref{rellb:fig:LB-1} and~\ref{fig:lbtree}.
First, we have two samples of requests $I, J\sim \+D_1$ from $d = 1$, and a random $K$. 
Fix a realization with $I=(\{1,2\},\{3\})$, $J=(\{1,2\},\{4\})$, and $K=2$.
We have two requests from each of $\{1,2\}\times I$ and $\{4\}\times J$: 
The resulting requests are $\{1,2\} \times\{1,2\}, \{1,2\}\times\{3\}, \{4\}\times\{1,2\}, \{4\}\times \{4\}$, in order. 
In the illustration, the online algorithm splits each unit uniformly among the coordinates of its request. 
Its final cost is $(3/2)^2$, while the offline optimum has cost $1$.

We establish the offline and online bounds separately for arbitrary $d$.

\begin{lemma}[Offline bound]
    \label{rellb:lem:LB-aux-offline}
    Every request sequence in the support of $\+D_d$ admits an integral allocation $z\in\{0,1\}^{\Omega_d}$ with $F_d(z)=1$.
\end{lemma}
\begin{proof}
We argue by induction on $d$. At depth zero, assigning one unit to
the only coordinate gives cost $1$. Suppose now that $d\ge1$ and
the claim holds at depth $d-1$.
Fix any realization $I,J,K$. By induction, $I$ and $J$ admit
allocations $z_I,z_J\in\{0,1\}^{\Omega_{d-1}}$ of cost $1$ under
$F_{d-1}$. Put $z_I$ in block $3-K$ and $z_J$ in block $K+2$,
leaving the other two blocks empty. This is feasible: the first
phase allows allocation in either block 1 or block 2, and the
second phase has to use block $K+2$. The resulting allocation is still
in $\{0,1\}^{\Omega_d}$. The two occupied blocks belong to different
sums in the definition of $F_d$, so its cost is $\max\{1,1\}=1$.
\end{proof}

\begin{lemma}[Online lower bound]
    \label{rellb:lem:LB-aux-online}
    For every randomized online algorithm, its final allocation $z$ on a request sequence sampled from $\+D_d$ satisfies $\E[F_d(z)]\ge(3/2)^d$, where the expectation is over both the sampled sequence and the algorithm's randomness.
\end{lemma}
\begin{proof}
It suffices to prove the bound for every deterministic online
algorithm: we may fix a randomized algorithm's coins, and then average the bound over those coins, which are independent
of the input. We argue by induction on $d$. At depth zero, the
unique request forces one unit onto the only coordinate, giving
cost $1$. Suppose now that $d\ge1$ and the bound holds for every
online algorithm at depth $d-1$. Fix a deterministic online
algorithm at depth $d$. All expectations below are over $I,J,K$.
Let $z=(z^{(1)},z^{(2)},z^{(3)},z^{(4)})$ be its final allocation.

During the first phase, the algorithm distributes each request between
blocks 1 and 2. Merging their allocations gives
$z^{(1)}+z^{(2)}$, which is a feasible online allocation for $I$.
The triangle inequality and induction hypothesis therefore give
\[
 \E\!\left[F_{d-1}(z^{(1)})+F_{d-1}(z^{(2)})\right]
 \ge \E\!\left[F_{d-1}(z^{(1)}+z^{(2)})\right]
 \ge \left(\frac{3}{2}\right)^{d-1}.
\]
The allocations in blocks 1 and 2 are fixed before $K$ is revealed
and remain unchanged in the second phase. Since $K$ is independent
and uniform on $\{1,2\}$, the expected cost in the selected block is
\begin{equation}\label{rellb:eq:game-first-phase}
 \E\!\left[F_{d-1}(z^{(K)})\right]
 =\frac{1}{2}\E\!\left[F_{d-1}(z^{(1)})+F_{d-1}(z^{(2)})\right]
 \ge\frac{1}{2}\left(\frac{3}{2}\right)^{d-1}.
\end{equation}

In the second phase, all requests lie in block $K+2$.
Conditional on $I$ and $K$, the sequence $J$ is still an independent
sample from $\+D_{d-1}$. The algorithm's decisions in this block form
an online allocation for $J$, with the first-phase allocation fixed.
Applying the induction hypothesis conditionally gives
\[
 \E\!\left[F_{d-1}(z^{(K+2)})\mid I,K\right]
 \ge\left(\frac{3}{2}\right)^{d-1}.
\]
Averaging over $I,K$ yields
\begin{equation}\label{rellb:eq:game-second-phase}
 \E\!\left[F_{d-1}(z^{(K+2)})\right]
 \ge\left(\frac{3}{2}\right)^{d-1}.
\end{equation}

Finally, for either value of $K$, we have
\[
 F_d(z)\ge F_{d-1}(z^{(K)})+F_{d-1}(z^{(K+2)}).
\]
Taking expectations and using
\eqref{rellb:eq:game-first-phase}--\eqref{rellb:eq:game-second-phase}, we obtain
\begin{align*}
 \E[F_d(z)]
 &\ge \E\!\left[F_{d-1}(z^{(K)})\right]
       +\E\!\left[F_{d-1}(z^{(K+2)})\right]\\
 &\ge \frac{1}{2}\left(\frac{3}{2}\right)^{d-1}
       +\left(\frac{3}{2}\right)^{d-1}
 =\left(\frac{3}{2}\right)^d.
\end{align*}
\end{proof}

\subsection{Reduction to Related Machines}

The main obstacle is that the allocation game restricts each request
$S$ to its own coordinates, whereas a job on related machines can run
on \emph{any} machine. Our reduction leaves every machine available.
It represents each game coordinate by a machine group and each request
by a batch of jobs, then uses the group sizes, speeds, and the objective
to make assignment outside the corresponding groups expensive.

Here is how this gives a valid online simulation. When a request $S$ arrives, we generate its corresponding batch of jobs  and run a scheduling algorithm on these jobs one at a time.
For each coordinate in $S$, we record the fraction of the batch's total volume assigned to its corresponding machine group and allocate that amount to the coordinate.
These fractions may total less than one because the scheduling algorithm may also assign jobs to groups corresponding to coordinates outside $S$.
The missing fraction is exactly the fraction of the batch's volume sent to those other groups. We put it on any one coordinate of $S$.
This completes a valid fractional allocation in the game immediately, before the next request arrives. 
The key bound below shows that the cost of this correction is small compared with the scheduling cost. 
No jobs are moved in the actual schedule; 
the correction is made only in the game.
Section~\ref{rellb:sec:depth-one} gives a complete illustrated example at $d=1$, including a quantitative transfer of the game's $3/2$ gap.

\subsubsection{From requests to job batches}
Fix $d\ge1$ and let $R=4^d$. List all $3^d$ possible requests as
$S_1,\ldots,S_{3^d}$ in lexicographic order, with the three possible
entries ordered as $\{1,2\}$, $\{3\}$, $\{4\}$.
Every sampled sequence is a subsequence of this fixed list.
We call $S_t$ a type-$t$ request.
These request sets partition the $R$ coordinates: a coordinate has
type $t$ precisely when it belongs to $S_t$, and its corresponding
machine group is given the same type.
The bijection between coordinates and machine groups is fixed before any
requests are sampled. 
We order the groups first by request type and then break ties by the natural lexicographic order on $\Omega_d$.%

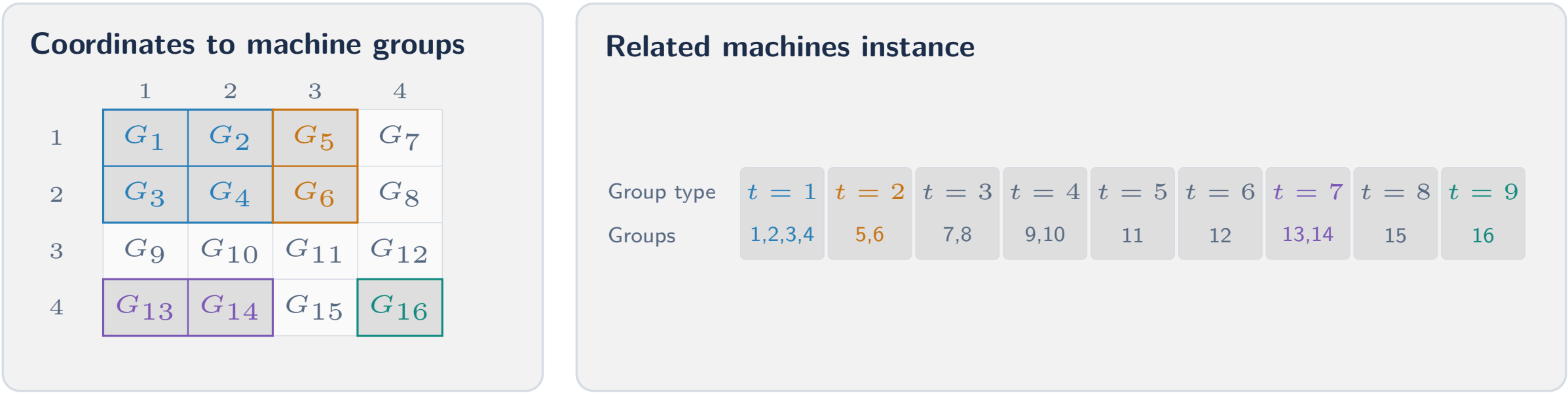
\begin{figure}[H]
    \centering
    \resizebox{\linewidth}{!}{%
        \input{fig/LB-2}%
    }
    \caption{From the allocation game to machine groups at depth two.
    Each cell on the left is one coordinate $(a,b)$ and is labeled by
    its corresponding group $G_g$. The right panel collects these groups
    into the nine possible request types, in lexicographic order.
    Matching colors correspond to the four arriving types $1,2,7,9$ in
    Figure~\ref{rellb:fig:LB-1}. All 16 machine groups exist before any jobs arrive.}
    \label{rellb:fig:LB-2}
\end{figure}

Correspondingly, we number the groups $G_1,\ldots,G_R$ by listing the coordinates of $S_1$ first, then those of $S_2$, and so on. 
Let
\[
 Q_t=\{\ell_t,\ell_t+1,\ldots,b_t\},
 \qquad b_t=\ell_t+|S_t|-1,
\]
be the indices of the groups corresponding to $S_t$, and write
$t(g)=t$ for $g\in Q_t$.  The set $Q_t$ contains the corresponding groups for the type-$t$ request.
Let
$\pi:[R]\to\Omega_d$ map each group index to its game coordinate,
so that $\pi(Q_t)=S_t$. Figure~\ref{rellb:fig:LB-2} shows this correspondence.
All $R$ groups are present even when their request types do not arrive.

Choose the number of machines and speeds for each group $g$ as follows:
\begin{equation}\label{rellb:eq:parameters}
 B=64R^2,\qquad
 m_g=B^{4g},\qquad s_g=B^{t(g)-2g}.
\end{equation}
Group $G_g$ has $m_g$ machines of speed $s_g$, and the total number of machines is $M=\sum_{g=1}^R m_g$.  
As $g$ increases, groups become larger and slower: 
$m_{g+1}/m_g=B^4$, while $s_{g+1}/s_g$ is either $B^{-2}$ or $B^{-1}$, according to whether the type stays the same or increases by one.

When request $S_t$ arrives, release a batch of
\begin{equation}\label{rellb:eq:lb-job-batch}
 n_t=B^{4b_t}=m_{b_t}\quad\text{jobs, each of size}\quad
 p_t=B^{t-4b_t}.
\end{equation}
Its total volume is $n_tp_t=B^t$.
We present these jobs to the scheduling algorithm one at a time,
requiring an irrevocable assignment before presenting the next job.
Only after the entire batch has been assigned do we reveal the
next request in the allocation game.

The parameters preserve a careful balance by serving two purposes. 
First, observe that the total capacity $m_gs_g$ of the groups increases exponentially in $g$.
This rapid growth paired with the total volume of each batch, tailored to its respective type, means that to send a substantial fraction of a batch to earlier small groups would force large loads, making the assignment costly. 
Second, each batch has only $n_t$ indivisible jobs.
That means the batch can occupy at most $n_t$ machines in a later group, regardless of how great the group's total capacity is. 
The lower speeds of these later groups would make such an assignment costly. 
For example,
at depth one the request $\{3\}$ becomes a batch with parameters tailored to
$G_3$. 
Its jobs are still allowed on $G_1,G_2,G_4$, but the earlier groups $G_1,G_2$ have lower total capacity and $G_4$ is slower. 
The objective defined next will quantify these two costs.

For a schedule, let $L_i$ be the processing-time load on machine $i$. 
If $i\in G_g$, then $L_i=\sum_{j\text{ assigned to }i}p_j/s_g$.
Within a corresponding group, the normalization has a simple meaning.
If a fraction $x_g$ of a type-$t$ batch's volume is assigned to one of its corresponding groups $G_g$ with $g\in Q_t$, its contribution to the average machine load in that group is
\begin{equation}\label{rellb:eq:example-average-load}
 \frac{x_g n_tp_t}{m_gs_g}
 =\frac{x_g B^t}{B^{4g}B^{t-2g}}
 =\frac{x_g}{B^{2g}}.
\end{equation}
Thus the fraction $x_g$ plays the role of the amount allocated to game coordinate $\pi(g)$. 
This motivates the load encoding used below.

\subsubsection{The symmetric scheduling objective}

To define our objective $\Psi$, we translate the machine load back into allocation-game inputs and then apply the allocation-game norm to the resulting vector. 
First, express that norm using group indices:
\[
 H_d(y_1,\ldots,y_R)
 :=F_d\bigl((y_{\pi^{-1}(\omega)})_{\omega\in\Omega_d}\bigr).
\]
Thus $H_d$ is exactly $F_d$ with its coordinates permuted according
to the correspondence between game coordinates and machine groups.
It acts on $R$ game coordinates, whereas the scheduling objective
$\Psi$ must be defined on $M$ individual machine loads.

For example, when $d=1$, the groups $G_1,G_2,G_3,G_4$ represent
game coordinates $1,2,3,4$, respectively, so no rearrangement is needed.
For nonnegative amounts $y_1,y_2,y_3,y_4$,
\[
 H_1(y_1,y_2,y_3,y_4)
 =F_1(y_1,y_2,y_3,y_4)
 =\max\{y_1+y_3,\ y_2+y_4\}.
\]
Here $y_g$ is the amount placed at the game coordinate represented
by $G_g$.

When $d=2$, the game coordinates are pairs $(a,b)\in[4]^2$.
The group order induced by the lexicographic ordering of requests differs from the row-by-row order of these coordinates,
as Figure~\ref{rellb:fig:LB-2} shows. Placing each $y_g$ at its corresponding
game coordinate gives
\[
 H_2(y_1,\ldots,y_{16})
 =F_2\!\left(
 \begin{pmatrix}
  y_1 & y_2 & y_5 & y_7\\
  y_3 & y_4 & y_6 & y_8\\
  y_9 & y_{10} & y_{11} & y_{12}\\
  y_{13} & y_{14} & y_{15} & y_{16}
 \end{pmatrix}
 \right),
\]
where row $a$ and column $b$ represent $(a,b)\in\Omega_2$.
For instance, $\pi(5)=(1,3)$, so the entry at $(1,3)$ is $y_5$;
this is exactly what the index $\pi^{-1}(1,3)=5$ specifies.
To evaluate the displayed expression, let $u_a$ be the $F_1$ cost of row $a$. 
For nonnegative $y$, the first row has cost $u_1=F_1(y_1,y_2,y_5,y_7)=\max\{y_1+y_5,y_2+y_7\}$, and the recursion then gives
\[
 H_2(y)=\max\{u_1+u_3,\ u_2+u_4\}.
\]
Thus $H_2$ uses the original norm $F_2$ after placing the group amounts in their game-coordinate positions; 
the amounts themselves do not change.

To see the intended relationship, encode a game allocation $y\in\R_{\ge0}^R$ by a machine-load vector $E(y)$: 
put load $y_g/B^{2g}$ on each of the $B^{4g}$ machines in $G_g$. 
We can recover $y_g$ exactly from this group's total load, since
\[
 \frac{1}{B^{2g}}\sum_{i\in G_g}E(y)_i
 =\frac{B^{4g}(y_g/B^{2g})}{B^{2g}}
 =y_g.
\]
A natural first attempt at a scheduling objective is therefore
\[
 H_d\!\left(
 \frac{\sum_{i\in G_1}L_i}{B^2},\ldots,
 \frac{\sum_{i\in G_R}L_i}{B^{2R}}
 \right).
\]
On $L=E(y)$, this expression equals $H_d(y)$ exactly. 
However, permuting the machine loads can change its value. 
Hence this expression need not be a symmetric norm.

To obtain symmetry, replace each group's total load by the sum of
the largest $m_g$ loads \emph{anywhere in the instance}.
For $L\in\R^M$, sort its absolute coordinates as
$|L|_1^\downarrow\ge\cdots\ge |L|_M^\downarrow$ and define
\begin{equation}\label{rellb:eq:lb-top-load-statistics}
 T_g(L):=\frac{1}{B^{2g}}\sum_{k=1}^{m_g}|L|_k^\downarrow
       =\frac{\operatorname{Top}_{m_g}(|L|)}{B^{2g}},
 \qquad g=1,\ldots,R.
\end{equation}
For nonnegative machine loads, this is simply the scaled sum of
the largest $m_g$ loads among all $M$ machines. 
Absolute values extend the same objective to a norm on signed vectors.

Our objective is to minimize
\begin{equation}\label{rellb:eq:lb-scheduling-objective}
 \Psi(L):=H_d\bigl(T_1(L),\ldots,T_R(L)\bigr).
\end{equation}
Thus $\Psi$ uses exactly the same norm as $H_d$, with
$T_g(L)$ in place of each game coordinate $y_g$. 
At depth one, the formula
$H_1(y)=\max\{y_1+y_3,y_2+y_4\}$ for $y\ge0$ becomes
\[
 \Psi(L)=\max\{T_1(L)+T_3(L),\ T_2(L)+T_4(L)\}.
\]
All factors and the function $H_d$ are fixed
before any jobs arrive.

The function $\Psi$ is a monotone symmetric norm. The following lemma
states how closely it preserves the game objective on encoded load
vectors.

\begin{lemma}\label{rellb:lem:embedding}
For every $y\in\R_{\ge0}^R$,
\[
 H_d(y)\le \Psi(E(y))
 \le\left(1+\frac{2R}{B^2-1}\right)H_d(y)
 \le2H_d(y).
\]
\end{lemma}

Before analyzing the reduction, we illustrate it at $d=1$.
The example explains how the machine instance simulates the game's
restrictions and preserves its cost. The general analysis follows
the illustration.

\subsubsection{Intuition Through an Illustration at Depth One}\label{rellb:sec:depth-one}
We fully illustrate the reduction at $d=1$, focusing on the difference
between the two settings: in the game, each request is restricted to
specified coordinates, whereas on related machines every job can be
assigned to any machine. The construction below shows how the speeds,
group sizes, and objective preserve the game's lower bound despite
this freedom.

\paragraph{The four groups and the two possible job sequences}
Think of $B$ as a sufficiently large integer constant. 
The concrete choice used below is $B=64R^2=1024$ where $R=4$.
The discussion below also applies to any larger integer $B$; 
increasing $B$ will make the losses in the reduction arbitrarily small.

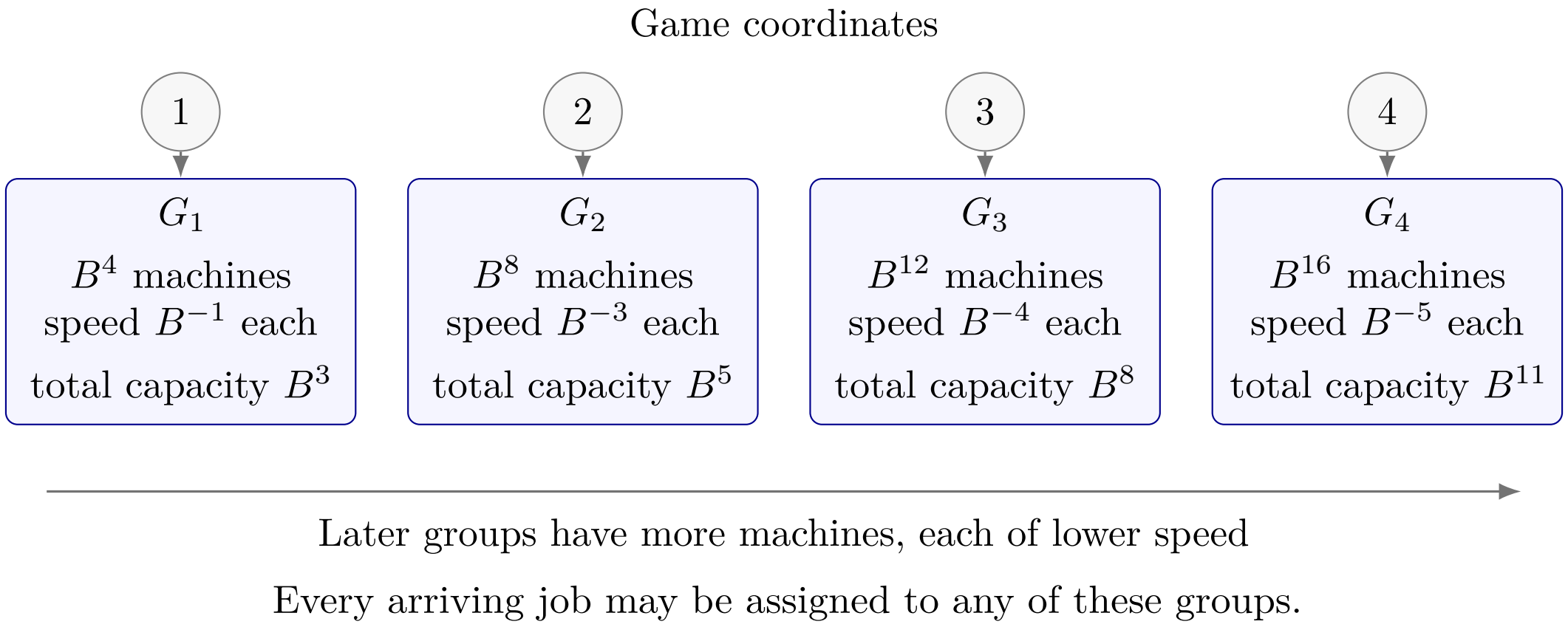
\begin{figure}[H]
\centering
\begin{tikzpicture}[
  font=\small,
  machinegroup/.style={draw=blue!55!black,fill=blue!4,rounded corners=3pt,
    align=center,text width=2.85cm,minimum height=2.2cm,inner sep=4pt},
  coordinate/.style={draw=black!50,fill=black!3,circle,minimum size=7mm},
  flow/.style={-{Latex[length=2mm]},semithick,draw=black!55}
]
\node[align=center] at (5.4,2.2) {Game coordinates};
\foreach \g/\xx in {1/0,2/3.6,3/7.2,4/10.8} {
  \node[coordinate] (c\g) at (\xx,1.4) {$\g$};
}
\node[machinegroup] (g1) at (0,-0.3)
  {$G_1$\\[4pt]$B^4$ machines\\speed $B^{-1}$ each\\[4pt]total capacity $B^3$};
\node[machinegroup] (g2) at (3.6,-0.3)
  {$G_2$\\[4pt]$B^8$ machines\\speed $B^{-3}$ each\\[4pt]total capacity $B^5$};
\node[machinegroup] (g3) at (7.2,-0.3)
  {$G_3$\\[4pt]$B^{12}$ machines\\speed $B^{-4}$ each\\[4pt]total capacity $B^8$};
\node[machinegroup] (g4) at (10.8,-0.3)
  {$G_4$\\[4pt]$B^{16}$ machines\\speed $B^{-5}$ each\\[4pt]total capacity $B^{11}$};
\foreach \g in {1,2,3,4} {
  \draw[flow] (c\g.south) -- (g\g.north);
}
\draw[flow] (-1.2,-2) -- (12,-2)
  node[midway,below=3pt] {Later groups have more machines, each of lower speed};
\node[align=center,text width=13.8cm] at (5.4,-3)
  {Every arriving job may be assigned to any of these groups.\\
   };
\end{tikzpicture}
\caption{The four groups at $d=1$. Each box represents an entire group,
not one machine.
Total capacity is $m_gs_g$, the amount of work a group can process per
unit time. In particular, $G_2$ has $B^2$ times the capacity of $G_1$.}
\label{rellb:fig:d1-groups}
\end{figure}

There are four game coordinates, and $G_g$ represents coordinate $g$.
Thus $H_1=F_1$, with
\[
 H_1(y)=\max\{y_1+y_3,\ y_2+y_4\}
 \qquad (y\ge0).
\]
All four groups in Figure~\ref{rellb:fig:d1-groups} are present before jobs
arrive. Their types are $t(1)=t(2)=1$, $t(3)=2$, and $t(4)=3$.

The first request from $\+D_1$ is always $\{1,2\}$. 
It becomes a batch of $B^8$ jobs each of size $B^{-7}$, with total volume $B$. 
After this entire batch has been assigned, an independent fair coin determines the second batch. 
The complete list of possible batches is
\begin{center}
\begin{tabular}{ccccc}
\toprule
Arrival & Game request & Corresponding groups & Jobs & Size of each job\\
\midrule
First & $\{1,2\}$ & $G_1,G_2$ & $B^8$ & $B^{-7}$\\
Second, probability $\frac12$ & $\{3\}$ & $G_3$ & $B^{12}$ & $B^{-10}$\\
Second, probability $\frac12$ & $\{4\}$ & $G_4$ & $B^{16}$ & $B^{-13}$\\
\bottomrule
\end{tabular}
\end{center}
The second batch has total volume $B^2$ or $B^3$, respectively.
Only one second batch arrives, which is unknown while the first batch is being scheduled. 
Recall that all jobs may be scheduled on any of the four groups.

\paragraph{Overview of the issues and the objective}
Three questions guide the illustration.
\begin{enumerate}
\renewcommand{\labelenumi}{(\roman{enumi})}
\item How can we simulate a restricted game request when every machine
is available?
\item How can groups with unequal capacities represent comparable game
coordinates?
\item How does the symmetric objective preserve the game cost? 
\end{enumerate}
The scheduling objective is
\[
 T_g(L)=\frac{\operatorname{Top}_{B^{4g}}(|L|)}{B^{2g}},
 \qquad
 \Psi(L)=\max\{T_1(L)+T_3(L),\ T_2(L)+T_4(L)\}.
\]
Each top-$k$ sum is over the set of all machine loads. 
In particular, $T_g$ is at least the total load in $G_g$, divided by $B^{2g}$.

\paragraph{Simulating the restricted request}
\label{rellb:sec:d1-restriction}
Consider the batch corresponding to $G_3$. 
Its game request is $\{3\}$, but its jobs can also be assigned to $G_1,G_2,G_4$. 
The following two cases demonstrate that these alternatives are expensive.

\emph{The earlier groups have too little capacity.}
Groups $G_1,G_2$ have much faster machines than $G_3$, but the batch corresponding to $G_3$ has a comparatively large volume. %
If $\Psi(L)\leq C$, then
$G_1,G_2$ can have at most $2CB$ work in total, a fraction $2C/B$ of this batch:
\begin{align*}
&T_1(L)+T_2(L)+T_3(L)+T_4(L)\le 2C
\implies s_1\sum_{i\in G_1}L_i+s_2\sum_{i\in G_2}L_i
\le s_1\Top_{m_1}(L)+s_2\Top_{m_2}(L)&\\
=&\>B(T_1(L)+T_2(L))\le B(T_1(L)+T_2(L)+T_3(L)+T_4(L))\le 2CB.
\end{align*}
We will see that there exists a scheduling solution with $C\ll B$, so a large fraction of the batch would only be assigned to $G_1,G_2$ by a particularly bad solution.
The total capacity of $G_1,G_2$ is too small to absorb much of the batch while keeping the objective small.

\emph{Machines in the later group are too slow.}
Group $G_4$ has $B^{16}$ machines and a much greater capacity than $G_3$, but the batch contains only
$B^{12}$ indivisible jobs and can be allocated across at most that many machines.
Its jobs cannot exploit all of $G_4$'s capacity. 
With speed $B^{-5}$ on each machine, placing a fraction $\eta$ of this batch on $G_4$ forces 
\[\Psi(L)
\ge T_3(L)
=\frac{\Top_{B^{12}(L)}}{B^6}
\ge\frac{\eta B^{12}B^{-10}/B^{-5}}{B^6}
=\eta B.\]
If $\Psi(L)\le C$, this allows only a fraction $\eta\le C/B$ of the batch to be allocated to $G_4$.

Thus almost all of this batch must go to $G_3$ when the objective cost is small. 
This is the substitute for the game's explicit restriction: 
all groups are available, but it's expensive to use them for batches of a different type.
The formal volume bound appears in Lemma~\ref{rellb:lem:LB-helper}.

\paragraph{How the objective accounts for unequal group capacities}
\label{rellb:sec:d1-capacities}
Different groups with the same type have different total capacities, yet the quality of our scheduling solution should be robust across different allocations of a batch within its corresponding type.
We see how the objective accounts for this as we take another look at the first batch, corresponding to request $\{1,2\}$.
For the moment, suppose it stays in $G_1,G_2$, with fractions $x$ and $1-x$ of its volume sent to the two groups. 
The following argument works for every $x\in[0,1]$.

Group $G_2$ has $B^2$ times as much total capacity as $G_1$, so its
average load can be much smaller. The objective compensates for this difference using a normalization of $B^{-2g}$ in $T_g$:
\[
 \begin{array}{c|cc}
  &G_1&G_2\\ \hline
  \text{Total capacity}&B^3&B^5\\
  \text{Average load}&x/B^2&(1-x)/B^4\\
  \text{Normalized total load}&
    B^4(x/B^2)/B^2=x& B^8((1-x)/B^4)/B^4=1-x
 \end{array}
\]
More generally, $G_{\ell_t+j}$ for $0\le j\le b_t$ has an additional $B^{2j}$ capacity over $G_{\ell_t}$ and so $T_{\ell_t+j}$ is normalized by an additional factor $B^{-2j}$.
Consequently $T_1(L)\ge x$ and $T_2(L)\ge1-x$, regardless of how
uneven the actual loads within each group are. The two fractions
therefore play the same roles as the amounts in game coordinates
$1$ and $2$.

\begin{figure}[H]
\centering
\begin{tikzpicture}[
  font=\small,
  decision/.style={draw=blue!55!black,fill=blue!4,rounded corners=3pt,
    align=center,text width=8.1cm,minimum height=1.1cm,inner sep=5pt},
  branch/.style={draw=black!50,fill=black!3,rounded corners=3pt,
    align=center,text width=6.1cm,minimum height=2.1cm,inner sep=5pt},
  offline/.style={draw=teal!65!black,fill=teal!5,rounded corners=3pt,
    align=center,text width=6.1cm,minimum height=1.5cm,inner sep=5pt},
  flow/.style={-{Latex[length=2mm]},semithick,draw=black!55}
]
\node[decision] (first) at (0,0)
  {First batch: arbitrary fractions $x$ to $G_1$, $1-x$ to $G_2$\\
   The next request has not been revealed.};
\node[branch] (left) at (-3.6,-2.7)
  {Second request $\{3\}$: corresponding group $G_3$\\[5pt]
   Game allocation $(x,1-x,1,0)$\\[5pt]
   $H_1=1+x$, so $\Psi(L)\ge1+x$};
\node[branch] (right) at (3.6,-2.7)
  {Second request $\{4\}$: corresponding group $G_4$\\[5pt]
   Game allocation $(x,1-x,0,1)$\\[5pt]
   $H_1=2-x$, so $\Psi(L)\ge2-x$};
\draw[flow] (first.south) -- (left.north)
  node[midway,above left,yshift=-4pt,xshift=-1pt] {$\frac12$};
\draw[flow] (first.south) -- (right.north)
  node[midway,above right,yshift=-4pt,xshift=1pt] {$\frac12$};
\node[align=center] at (0,-4.25)
  {Offline knows the branch before assigning the first batch:};
\node[offline] at (-3.6,-5.55)
  {First batch to $G_2$, second to $G_3$\\[4pt]
   Game allocation $(0,1,1,0)$; $H_1=1$};
\node[offline] at (3.6,-5.55)
  {First batch to $G_1$, second to $G_4$\\[4pt]
   Game allocation $(1,0,0,1)$; $H_1=1$};
\end{tikzpicture}
\caption{The game's gap inside the machine instance. 
For schedules assigning batches only to their corresponding groups, the first batch always incurs expected cost at least $3/2$. 
An offline algorithm chooses its first group using knowledge of the second batch. 
The surrounding discussion explains why assignments outside the corresponding groups change this comparison only slightly, and why the offline scheduling cost is close to $1$.}
\label{rellb:fig:d1-branches}
\end{figure}
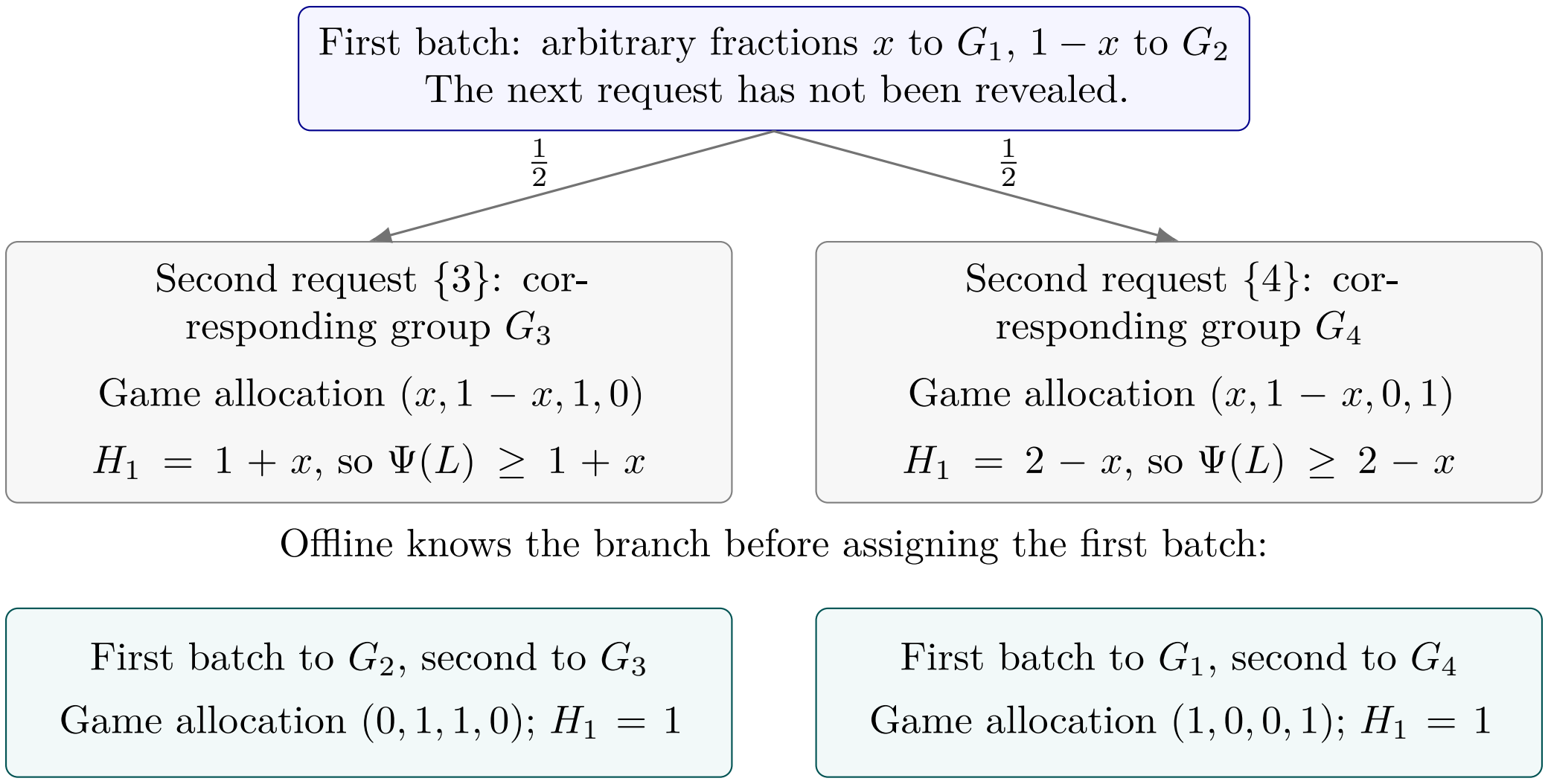

If the second batch is also confined to its corresponding group, the two
possible game allocations are $(x,1-x,1,0)$ and $(x,1-x,0,1)$.
Their costs are $1+x$ and $2-x$, as Figure~\ref{rellb:fig:d1-branches}
shows. Since the second request is unknown when the first batch is
assigned, every split gives expected cost at least
\begin{equation}\label{rellb:eq:d1-ideal-online}
 \frac12(1+x)+\frac12(2-x)=\frac32.
\end{equation}
Even putting the entire first batch in $G_2$ gives costs $1$ and $2$
in the two branches, with the same average.

An arbitrary schedule may send some volume outside the corresponding groups. 
The preceding restriction argument makes the missing fractions small in good solutions, so we can complete a valid game allocation at only a small additional cost. 
This is the online simulation formalized later in Lemma~\ref{rellb:lem:LB-online}. 
Applying these bounds to the two arriving batches in our example gives
\begin{equation}\label{rellb:eq:d1-online}
 \E[\Psi(L)]\ge\frac{3/2}{1+4/B}.
\end{equation}
The resulting lower bound tends to $3/2$ as $B$ increases.
No equal split or equal machine loads are required for this online comparison.

\paragraph{The objective preserves the game cost almost exactly}
\label{rellb:sec:d1-objective}
The final question concerns the offline direction: does a cheap game allocation give a cheap machine schedule? 
We care about this because, knowing the clean and simple optimum of the allocation game, we can upper bound the slightly messier optimum of the scheduling game.
Once we upper bound the scheduling optimum, we can lower bound the competitive ratio of every scheduling algorithm using \eqref{rellb:eq:d1-online}.

Translate the group load vector $y$ into a corresponding machine load vector by putting load $y_g/B^{2g}$ on each of the $B^{4g}$ machines in $G_g$, and call this vector $E(y)$. 
The contribution $T_g$ from $G_g$ in $E(y)$ is then exactly $y_g$. %
The only discrepancy in this translation, inherent to the scheduling objective, comes from using global top-$k$ sums in place of group totals. 
Group $i$'s normalized total load is $\sum_{j\in G_i}L_j/B^{2i}=y_i$, but $T_i$ uses a top-$m_i$ sum and can instead end up counting loads from another group $G_g$ totaling at most $B^{-2|i-g|}y_g$. %
These extra contributions decay geometrically with the distance between the groups. 
The proof of Lemma~\ref{rellb:lem:embedding} %
therefore gives
\begin{equation}\label{rellb:eq:d1-sharp-embedding}
 H_1(y)\le \Psi(E(y))
 \le\left(1+\frac{8}{B^2-1}\right)H_1(y)\qquad\forall y\in\R_{\ge 0}^R.
\end{equation}
Increasing $B$ makes this multiplicative error arbitrarily small, uniformly over all $y\ge0$. 
For $B=1024$, it is less than $\num{0.000008}$.
Thus the normalization in $T_g$ recovers the group amounts, and the separation between group sizes makes the symmetric objective $\Psi$ a close approximation of $H_d$.

In the offline regime, the algorithm knows the second request in advance. It can send the two batches to
$G_2,G_3$ in the first branch or to $G_1,G_4$ in the other branch,
as shown in Figure~\ref{rellb:fig:d1-branches}. 
The number of jobs in each batch is a multiple of the number of machines in each of its corresponding groups so we can distribute each batch evenly within any of its corresponding groups to get an integral schedule.
These schedules realize
$E(0,1,1,0)$ and $E(1,0,0,1)$, whose game costs are both $1$.
Hence the scheduling optimum is bounded
\begin{equation}\label{rellb:eq:d1-offline}
 \operatorname{OPT}\le1+\frac{8}{B^2-1}.
\end{equation}

\paragraph{The competitive ratio bound}
\label{rellb:sec:d1-comp-rat}

Combining the online and offline comparisons gives competitive ratio at least %
\[
\frac{\E[\Psi(L)]}{\OPT}\ge
 \frac{\frac{3}{2}/(1+4/B)}{1+8/(B^2-1)}>1.49
 \qquad\text{for }B=1024
\]
for all scheduling algorithms on this family of instances.
The two losses have different sources: 
$1+4/B$ is a small correction for assignments outside the corresponding groups%
, and $1+8/(B^2-1)$ is a small distortion from using global top-$k$ sums. 
Both vanish as $B$ grows, so the related-machine lower bound approaches the game's $3/2$ gap.

\subsubsection{Analysis of the Reduction}\label{rellb:sec:reduction-analysis}
We now analyze the construction for general $d$. 
We first verify that $\Psi$ is a symmetric norm and prove the objective comparison. 
We then bound assignments outside the corresponding groups and transfer the offline and online guarantees from the game.

\paragraph{Preservation of the objective}

Permuting the machines leaves every $T_g(L)$ unchanged and hence leaves $\Psi(L)$ unchanged, even though $H_d$ itself need not be symmetric.
Moreover, each $T_g$ is a norm. 
Their coordinatewise triangle inequalities, followed by monotonicity and the triangle inequality of $H_d$, give $\Psi(L+L')\le \Psi(L)+\Psi(L')$. 
Absolute homogeneity, positive definiteness, and monotonicity follow directly as well.
Thus $\Psi$ is a monotone symmetric norm on the machine loads.

\begin{proof}[Proof of Lemma~\ref{rellb:lem:embedding}]
For each $i$, the sum of the largest $m_i$ loads is at least the
sum of the loads in $G_i$, so
\[
 T_i(E(y))\ge\frac{m_i(y_i/B^{2i})}{B^{2i}}=y_i.
\]
Monotonicity of $H_d$ then gives $\Psi(E(y))=H_d(T_1(E(y)),\ldots,T_R(E(y)))\ge H_d(y)$.

For the upper bound, at most $\min\{m_i,m_g\}$ machines from $G_g$ can contribute to the largest $m_i$ loads. 
Hence,
\[
 T_i(E(y))
 \le\frac{1}{B^{2i}}\sum_{g=1}^R\min\{m_i,m_g\}\frac{y_g}{B^{2g}}
 =\sum_{g=1}^R B^{-2|i-g|}y_g
 =y_i+v_i,
 \qquad
 v_i:=\sum_{g\ne i}B^{-2|i-g|}y_g.
\]
We bound the norm of the entire error vector $v$.
The recursive definition gives $H_d(e_g)=1$ for each coordinate
unit vector $e_g$. Thus, for nonnegative vectors, the triangle
inequality gives $H_d(v)\le\sum_i v_i$, and monotonicity gives
$y_g\le H_d(y)$. Consequently,
\begin{align*}
 H_d(v)
 &\le\sum_{g=1}^R y_g\sum_{i\ne g}B^{-2|i-g|}
 \le\frac{2}{B^2-1}\sum_{g=1}^R y_g\\
 &\le\frac{2R}{B^2-1}H_d(y).
\end{align*}
Finally, monotonicity and the triangle inequality yield
\begin{align*}
 \Psi(E(y))&\le H_d(y+v)\le H_d(y)+H_d(v)\\
 &\le\left(1+\frac{2R}{B^2-1}\right)H_d(y)
 \le2H_d(y),
\end{align*}
where the last inequality uses $B^2-1\ge2R$.
\end{proof}

\paragraph{How the request restrictions are simulated}
We now make the preceding intuition precise. If a schedule has cost
$C$, the fraction of any type-$t$ batch assigned outside its
corresponding groups is at most $C/(16R)$. This bound allows outside assignments; 
it charges their volume to the schedule's cost. 
Since there are at most $R$ arriving requests each allocating one unit, completing all the missing game allocations will add at most $C/16$ to the game cost. %

\begin{lemma}[Cost of assigning outside the corresponding groups]
\label{rellb:lem:LB-helper}
For any integral schedule with final loads $L$ and cost $C=\Psi(L)$,
the volume from the type-$t$ batch assigned outside $Q_t$ is at most
\[
 \frac{C}{16R}B^t.
\]
\end{lemma}
\begin{proof}
We bound assignments to earlier groups and later groups separately.
The definition of $H_d$ gives $H_d(e_g)=1$, so
$C=H_d(T_1(L),\ldots,T_R(L))\ge T_g(L)$ for every $g$.

\emph{Earlier groups have too little capacity.}
Let $W_g$ be the total volume of all jobs assigned to $G_g$.
The largest $m_g$ loads have at least the sum of the loads in $G_g$.
Therefore
\[
 C\ge T_g(L)\ge\frac{W_g/s_g}{B^{2g}}
 =\frac{W_g}{B^{t(g)}},
 \qquad\text{so}\qquad W_g\le C B^{t(g)}.
\]
For $g<\ell_t$ we have $t(g)\le t-1$. Summing over these groups
bounds the type-$t$ volume assigned to them by
\[
 \sum_{g<\ell_t}W_g\le R C B^{t-1}.
\]

\emph{Machines in later groups are too slow.}
Let $W_{\mathrm{late}}$ be the type-$t$ volume assigned to groups
$g>b_t$. If $b_t=R$, this volume is zero. Otherwise every such machine
has speed at most $s_{b_t+1}=B^{t-2b_t-1}$.
Because the batch contains only $n_t=m_{b_t}$ indivisible jobs,
at most $m_{b_t}$ machines receive any of this volume. The sum of the
largest $m_{b_t}$ final loads is at least the total load contributed
by these jobs. Hence
\[
 C\ge T_{b_t}(L)
 \ge\frac{W_{\mathrm{late}}/s_{b_t+1}}{B^{2b_t}}
 =B^{1-t}W_{\mathrm{late}}.
\]
It follows that $W_{\mathrm{late}}\le C B^{t-1}$.

Adding the two bounds, the volume assigned outside $Q_t$ is at most
\[
 (R+1)C B^{t-1}
 =\frac{R+1}{B}C B^t
 \le\frac{C}{16R}B^t,
\]
by the choice $B=64R^2$.
\end{proof}

Appendix~\ref{rellb:app:depth-two} gives a further illustration
of the reduction at depth $d=2$.

\paragraph{Transferring the offline and online bounds}
An offline allocation in the game translates into a cheap integral schedule using only the corresponding groups. 
However, an arbitrary online machine schedule may assign jobs from each batch to any machine.
We translate such a schedule of at most some specific cost back into the game by completing the bounded fractions assigned to the corresponding groups, as described at the start of the reduction.

\begin{lemma}[Offline schedule]
\label{rellb:lem:offline}
For every sampled request sequence, the resulting scheduling instance
has offline optimum at most $2$.
\end{lemma}
\begin{proof}
By Lemma~\ref{rellb:lem:LB-aux-offline}, the game admits an integral (0-1) allocation, which we write in group coordinates as $z^*$, with $H_d(z^*)=1$. 
Each arriving request $S_t$ chooses the unique group $g\in Q_t$ with $z^*_g=1$.
Send its entire batch to $G_g$ and balance the jobs equally among the machines in that group.
This is integral because $m_g=B^{4g}$ divides $n_t=B^{4b_t}$.
Every machine in a chosen group has load
\[
 \frac{n_tp_t}{m_gs_g}=B^{-2g}.
\]
Since different requests have disjoint corresponding groups, the resulting load vector is exactly $E(z^*)$. 
Lemma~\ref{rellb:lem:embedding} gives $\Psi(E(z^*))\le2H_d(z^*)=2$.
\end{proof}

\begin{lemma}[Online schedule]
\label{rellb:lem:LB-online}
For every randomized online scheduling algorithm, the final load vector $L$ satisfies
\[
 \E[\Psi(L)]\ge\frac{16}{17}\left(\frac32\right)^d,
\]
where the expectation is over the request sequence sampled from
$\+D_d$ and the algorithm's randomness.
\end{lemma}
\begin{proof}
Simulate the scheduling algorithm to obtain an online algorithm for
the allocation game. Upon receiving $S_t$, generate its batch and
run the scheduling algorithm on these jobs. For each $g\in Q_t$, set
\[
 x_g=\frac{\text{volume from this batch assigned to }G_g}{B^t},
 \qquad
 \delta_t=1-\sum_{g\in Q_t}x_g.
\]
Assign amount $x_g$ to coordinate $\pi(g)$, and put the remaining
amount $\delta_t$ on $\pi(\ell_t)\in S_t$. This is a valid online
allocation: it uses only the completed batch and assigns exactly one
unit within $S_t$. Disjointness ensures that each group coordinate
is associated with just one possible request. Set $x_g=0$ for types
that do not arrive. The final game allocation, in group coordinates, is
\[
 \hat x=x+\sum_{t:\,S_t\text{ arrives}}\delta_t e_{\ell_t}.
\]
Here we complete the game allocation only; the scheduling algorithm's
assignments remain unchanged. Lemma~\ref{rellb:lem:LB-aux-online} bounds the quality of the allocation game solution
\[
 \E[H_d(\hat x)]\ge\left(\frac32\right)^d.
\]

It remains to bound this game cost by the scheduling cost.
For each group, let $W_g$ be the total volume assigned to it from
all batches and set $z_g=W_g/B^{t(g)}$. For the final machine loads,
\[
 T_g(L)\ge\frac{W_g/s_g}{B^{2g}}=z_g\ge x_g,
\]
so monotonicity gives $H_d(x)\le \Psi(L)$.
Lemma~\ref{rellb:lem:LB-helper} bounds the fraction sent outside the
corresponding groups by $\delta_t\le \Psi(L)/(16R)$.
There are exactly $2^d\le R$ arriving requests, and hence
\[
 \sum_{t:\,S_t\text{ arrives}}\delta_t\le\frac{\Psi(L)}{16}.
\]
Since $H_d(e_{\ell_t})=1$, completing the missing fractions costs
at most their sum. Therefore, for every realization,
\[
 H_d(\hat x)
 \le H_d(x)+\sum_{t:\,S_t\text{ arrives}}\delta_t
 \le\frac{17}{16}\Psi(L).
\]
Taking expectations proves the claim.
\end{proof}

We can now conclude the proof of Theorem~\ref{rellb:thm:main}.
\begin{proof}[Proof of Theorem~\ref{rellb:thm:main}]
Lemma~\ref{rellb:lem:offline} bounds the offline cost by $2$ for every
request sequence. Lemma~\ref{rellb:lem:LB-online} gives expected online
cost at least $\frac{16}{17}(3/2)^d$ over the sampled sequence and
the algorithm's randomness. Thus, for every randomized online
algorithm, some sequence gives competitive ratio at least
$\frac{8}{17}(3/2)^d$.
Finally,
\[
 B^{4R}\le M=\sum_{g=1}^R m_g\le2B^{4R},
 \qquad \log B=\Theta(\log R),
\]
so $\log M=\Theta(R\log R)$. 
With $R=4^d$ and $\alpha=\log_4(3/2)$, this yields
\[
 (3/2)^d=R^\alpha
 =\Theta\!\left((\log M/\log\log M)^\alpha\right),
\]
which proves the theorem.
\end{proof}

%% file: fig/LB-1.tex
\begin{tikzpicture}[x=1mm,y=-1mm,inner sep=0pt,outer sep=0pt]
\colorlet{LBPanelFill}{black!5}
\colorlet{LBHeaderFill}{black!9}
\colorlet{LBCellFill}{black!13}
\colorlet{LBGridFill}{black!2}
\definecolor{LBInk}{HTML}{1B2D49}
\definecolor{LBMuted}{HTML}{586A82}
\definecolor{LBZero}{HTML}{A3ADBA}
\definecolor{LBBorder}{HTML}{D6DCE3}
\definecolor{LBBlue}{HTML}{287FBA}
\definecolor{LBOrange}{HTML}{C77414}
\definecolor{LBPurple}{HTML}{7C58B5}
\definecolor{LBTeal}{HTML}{138B80}
\tikzset{
  lb panel/.style={draw=LBBorder,fill=LBPanelFill,line width=.45pt,
    rounded corners=1.9mm},
  lb header/.style={draw=none,fill=LBHeaderFill,rounded corners=1mm},
  lb title/.style={font=\sffamily\bfseries\fontsize{8.4}{10}\selectfont,
    text=LBInk,anchor=west},
  lb value/.style={font=\fontsize{8.3}{10}\selectfont},
  lb axis/.style={font=\fontsize{6.4}{7}\selectfont,text=LBMuted},
  lb arrow/.style={-{Stealth[length=1.15mm,width=1.25mm]},
    draw=LBMuted,line width=.7pt}
}

\newcommand{\LBGrid}{%
  \path[fill=LBGridFill] (0,0) rectangle (4*\LBs,4*\LBs);
  \foreach \i in {0,...,4}{%
    \draw[LBBorder,line width=.20pt] (\i*\LBs,0) -- (\i*\LBs,4*\LBs);
    \draw[LBBorder,line width=.20pt] (0,\i*\LBs) -- (4*\LBs,\i*\LBs);
  }
  \foreach \i in {1,...,4}{%
    \node[lb axis] at ({(\i-.5)*\LBs},-2.1) {\i};
    \node[lb axis] at (-3.2,{(\i-.5)*\LBs}) {\i};
  }
}

\newcommand{\LBRegion}[5]{%
  \draw[fill=LBCellFill,draw=#5,line width=.42pt]
    (#1*\LBs,#2*\LBs) rectangle ({(#1+#3)*\LBs},{(#2+#4)*\LBs});
  \ifnum#3>1\relax
    \pgfmathtruncatemacro{\LBlast}{#3-1}
    \foreach \i in {1,...,\LBlast}{%
      \draw[#5,line width=.32pt]
        ({(#1+\i)*\LBs},#2*\LBs) -- ({(#1+\i)*\LBs},{(#2+#4)*\LBs});
    }
  \fi
  \ifnum#4>1\relax
    \pgfmathtruncatemacro{\LBlast}{#4-1}
    \foreach \i in {1,...,\LBlast}{%
      \draw[#5,line width=.32pt]
        (#1*\LBs,{(#2+\i)*\LBs}) -- ({(#1+#3)*\LBs},{(#2+\i)*\LBs});
    }
  \fi
}
\newcommand{\LBValue}[4]{%
  \node[lb value,text=#4] at ({(#2-.5)*\LBs},{(#1-.5)*\LBs}) {$#3$};
}
\newcommand{\LBRequestTitle}[3]{%
  \node[circle,fill=#3,draw=none,minimum size=3.5mm,inner sep=0pt,
    font=\bfseries\fontsize{6.5}{7}\selectfont,text=white] at (#1,13.4) {#2};
  \node[lb title] at ({#1+3},13.4) {Request #2};
}
\tikzset{text=LBInk}
  \path[use as bounding box] (0,0) rectangle (178.6,110.4);
  \path[lb header] (2.8,3.3) rectangle (86.9,7.8);
  \path[lb header] (91.7,3.3) rectangle (175.8,7.8);
  \node[font=\sffamily\fontsize{7}{8}\selectfont] at (44.85,5.75)
    {FIRST PART: $\{1,2\}\times I$};
  \node[font=\sffamily\fontsize{7}{8}\selectfont] at (133.75,5.75)
    {SECOND PART: $\{4\}\times J$};

  \path[lb panel] (2.9,9.6) rectangle (42.3,57.3);
  \path[lb panel] (47.4,9.6) rectangle (86.9,57.3);
  \path[lb panel] (91.8,9.6) rectangle (131.2,57.3);
  \path[lb panel] (136.3,9.6) rectangle (175.7,57.3);
  \LBRequestTitle{6.45}{1}{LBBlue}
  \LBRequestTitle{50.85}{2}{LBOrange}
  \LBRequestTitle{95.4}{3}{LBPurple}
  \LBRequestTitle{139.9}{4}{LBTeal}
  \node[lb value,text=LBBlue] at (22.1,18.5) {$\{1,2\}\times\{1,2\}$};
  \node[lb value,text=LBOrange] at (66.6,18.5) {$\{1,2\}\times\{3\}$};
  \node[lb value,text=LBPurple] at (111,18.5) {$\{4\}\times\{1,2\}$};
  \node[lb value,text=LBTeal] at (155.6,18.5) {$\{4\}\times\{4\}$};
  \foreach \x in {43.6,88.1,132.6}
    \draw[lb arrow] (\x,34.4) -- ++(2.5,0);

  \def\LBs{6.1}
  \begin{scope}[shift={(12.9,26.8)}]
    \LBGrid
    \LBRegion{0}{0}{2}{2}{LBBlue}
    \foreach \r in {1,2}{\foreach \c in {1,2}{
      \LBValue{\r}{\c}{1/4}{LBBlue}}}
  \end{scope}
  \begin{scope}[shift={(57.4,26.8)}]
    \LBGrid
    \LBRegion{2}{0}{1}{2}{LBOrange}
    \LBValue{1}{3}{1/2}{LBOrange}
    \LBValue{2}{3}{1/2}{LBOrange}
  \end{scope}
  \begin{scope}[shift={(101.9,26.8)}]
    \LBGrid
    \LBRegion{0}{3}{2}{1}{LBPurple}
    \LBValue{4}{1}{1/2}{LBPurple}
    \LBValue{4}{2}{1/2}{LBPurple}
  \end{scope}
  \begin{scope}[shift={(146.4,26.8)}]
    \LBGrid
    \LBRegion{3}{3}{1}{1}{LBTeal}
    \LBValue{4}{4}{1}{LBTeal}
  \end{scope}

  \path[lb panel] (2.9,61.9) rectangle (86.9,107.0);
  \path[lb panel] (91.8,61.9) rectangle (175.7,107.0);
  \node[lb title,font=\sffamily\bfseries\fontsize{9.3}{11}\selectfont]
    at (6.1,65.2) {Online allocation};
  \node[lb title,font=\sffamily\bfseries\fontsize{9.3}{11}\selectfont]
    at (94.9,65.2) {Offline optimum};

  \begin{scope}[shift={(12.9,74.0)}]
    \LBGrid
    \LBRegion{0}{0}{2}{2}{LBBlue}
    \LBRegion{2}{0}{1}{2}{LBOrange}
    \LBRegion{0}{3}{2}{1}{LBPurple}
    \LBRegion{3}{3}{1}{1}{LBTeal}
    \foreach \r in {1,2}{\foreach \c in {1,2}{
      \LBValue{\r}{\c}{1/4}{LBBlue}}}
    \LBValue{1}{3}{1/2}{LBOrange}
    \LBValue{2}{3}{1/2}{LBOrange}
    \LBValue{4}{1}{1/2}{LBPurple}
    \LBValue{4}{2}{1/2}{LBPurple}
    \LBValue{4}{4}{1}{LBTeal}
    \foreach \r/\c in {1/4,2/4,3/1,3/2,3/3,3/4,4/3}
      \node[lb axis,text=LBZero] at ({(\c-.5)*\LBs},{(\r-.5)*\LBs}) {$0$};
  \end{scope}
  \begin{scope}[shift={(101.9,74.0)}]
    \LBGrid
    \LBRegion{0}{0}{2}{2}{LBBlue}
    \LBRegion{2}{0}{1}{2}{LBOrange}
    \LBRegion{0}{3}{2}{1}{LBPurple}
    \LBRegion{3}{3}{1}{1}{LBTeal}
    \LBValue{1}{2}{1}{LBBlue}
    \LBValue{1}{3}{1}{LBOrange}
    \LBValue{4}{1}{1}{LBPurple}
    \LBValue{4}{4}{1}{LBTeal}
    \foreach \r/\c in {1/1,1/4,2/1,2/2,2/3,2/4,3/1,3/2,3/3,3/4,4/2,4/3}
      \node[lb axis,text=LBZero] at ({(\c-.5)*\LBs},{(\r-.5)*\LBs}) {$0$};
  \end{scope}

  \node[anchor=west,font=\sffamily\fontsize{8}{10}\selectfont] at (41.6,72.3)
    {Cost of each row under $F_1$:};
  \node[anchor=west,lb value] at (41.6,77.4) {$(3/4,\,3/4,\,0,\,3/2)$};
  \node[anchor=north west,font=\fontsize{9}{11}\selectfont] at (41.2,87.8)
    {$\begin{aligned}F_2&=\max\{3/4+0,\,3/4+3/2\}\\&=9/4\end{aligned}$};
  \node[anchor=west,font=\sffamily\fontsize{8}{10}\selectfont] at (130.6,72.3)
    {Cost of each row under $F_1$:};
  \node[anchor=west,lb value] at (130.6,77.4) {$(1,\,0,\,0,\,1)$};
  \node[anchor=north west,font=\fontsize{9}{11}\selectfont] at (130.2,86.3)
    {$\begin{aligned}F_2&=\max\{1+0,\,0+1\}\\&=1\end{aligned}$};
\end{tikzpicture}

%% file: fig/LB-2.tex
\begin{tikzpicture}[x=1mm,y=-1mm,inner sep=0pt,outer sep=0pt]
\colorlet{LBPanelFill}{black!5}
\colorlet{LBHeaderFill}{black!9}
\colorlet{LBCellFill}{black!13}
\colorlet{LBGridFill}{black!2}
\definecolor{LBInk}{HTML}{1B2D49}
\definecolor{LBMuted}{HTML}{586A82}
\definecolor{LBZero}{HTML}{A3ADBA}
\definecolor{LBBorder}{HTML}{D6DCE3}
\definecolor{LBBlue}{HTML}{287FBA}
\definecolor{LBOrange}{HTML}{C77414}
\definecolor{LBPurple}{HTML}{7C58B5}
\definecolor{LBTeal}{HTML}{138B80}
\tikzset{
  lb panel/.style={draw=LBBorder,fill=LBPanelFill,line width=.45pt,
    rounded corners=1.9mm},
  lb header/.style={draw=none,fill=LBHeaderFill,rounded corners=1mm},
  lb title/.style={font=\sffamily\bfseries\fontsize{8.4}{10}\selectfont,
    text=LBInk,anchor=west},
  lb value/.style={font=\fontsize{8.3}{10}\selectfont},
  lb axis/.style={font=\fontsize{6.4}{7}\selectfont,text=LBMuted},
  lb arrow/.style={-{Stealth[length=1.15mm,width=1.25mm]},
    draw=LBMuted,line width=.7pt}
}

\newcommand{\LBGrid}{%
  \path[fill=LBGridFill] (0,0) rectangle (4*\LBs,4*\LBs);
  \foreach \i in {0,...,4}{%
    \draw[LBBorder,line width=.20pt] (\i*\LBs,0) -- (\i*\LBs,4*\LBs);
    \draw[LBBorder,line width=.20pt] (0,\i*\LBs) -- (4*\LBs,\i*\LBs);
  }
  \foreach \i in {1,...,4}{%
    \node[lb axis] at ({(\i-.5)*\LBs},-2.1) {\i};
    \node[lb axis] at (-3.2,{(\i-.5)*\LBs}) {\i};
  }
}

\newcommand{\LBRegion}[5]{%
  \draw[fill=LBCellFill,draw=#5,line width=.42pt]
    (#1*\LBs,#2*\LBs) rectangle ({(#1+#3)*\LBs},{(#2+#4)*\LBs});
  \ifnum#3>1\relax
    \pgfmathtruncatemacro{\LBlast}{#3-1}
    \foreach \i in {1,...,\LBlast}{%
      \draw[#5,line width=.32pt]
        ({(#1+\i)*\LBs},#2*\LBs) -- ({(#1+\i)*\LBs},{(#2+#4)*\LBs});
    }
  \fi
  \ifnum#4>1\relax
    \pgfmathtruncatemacro{\LBlast}{#4-1}
    \foreach \i in {1,...,\LBlast}{%
      \draw[#5,line width=.32pt]
        (#1*\LBs,{(#2+\i)*\LBs}) -- ({(#1+#3)*\LBs},{(#2+\i)*\LBs});
    }
  \fi
}
\newcommand{\LBValue}[4]{%
  \node[lb value,text=#4] at ({(#2-.5)*\LBs},{(#1-.5)*\LBs}) {$#3$};
}
\newcommand{\LBRequestTitle}[3]{%
  \node[circle,fill=#3,draw=none,minimum size=3.5mm,inner sep=0pt,
    font=\bfseries\fontsize{6.5}{7}\selectfont,text=white] at (#1,13.4) {#2};
  \node[lb title] at ({#1+3},13.4) {Request #2};
}
\tikzset{text=LBInk}
\path[use as bounding box] (0,0) rectangle (114.4,30.6);
  \path[lb panel,rounded corners=1.2mm] (2.1,2.0) rectangle (40.3,29.4);
  \path[lb panel,rounded corners=1.2mm] (42.7,2.0) rectangle (112.7,29.4);
  \node[lb title,font=\sffamily\bfseries\fontsize{6.15}{7.2}\selectfont]
    at (4.0,5.0) {Coordinates to machine groups};
  \node[lb title,font=\sffamily\bfseries\fontsize{6.15}{7.2}\selectfont]
    at (44.7,5.0) {Related machines instance};

  \def\LBs{4}
  \begin{scope}[shift={(9.2,9.5)},xscale=1.5,
    lb axis/.append style={font=\fontsize{4.5}{5.4}\selectfont},
    lb value/.append style={font=\fontsize{5.0}{6}\selectfont}]
    \path[fill=LBGridFill] (0,0) rectangle (16,16);
    \foreach \i in {0,...,4}{%
      \draw[LBBorder,line width=.2pt] (\i*4,0) -- (\i*4,16);
      \draw[LBBorder,line width=.2pt] (0,\i*4) -- (16,\i*4);
    }
    \foreach \i in {1,...,4}{%
      \node[lb axis] at ({(\i-.5)*4},-1.3) {\i};
      \node[lb axis] at (-2.2,{(\i-.5)*4}) {\i};
    }
    \LBRegion{0}{0}{2}{2}{LBBlue}
    \LBRegion{2}{0}{1}{2}{LBOrange}
    \LBRegion{0}{3}{2}{1}{LBPurple}
    \LBRegion{3}{3}{1}{1}{LBTeal}
    \foreach \r/\c/\g/\accent in {
      1/1/1/LBBlue,1/2/2/LBBlue,1/3/5/LBOrange,1/4/7/LBMuted,
      2/1/3/LBBlue,2/2/4/LBBlue,2/3/6/LBOrange,2/4/8/LBMuted,
      3/1/9/LBMuted,3/2/10/LBMuted,3/3/11/LBMuted,3/4/12/LBMuted,
      4/1/13/LBPurple,4/2/14/LBPurple,4/3/15/LBMuted,4/4/16/LBTeal}
      {\LBValue{\r}{\c}{G_{\g}}{\accent}}
  \end{scope}

  \node[anchor=west,font=\sffamily\fontsize{4.4}{5.3}\selectfont,text=LBMuted]
    at (44.9,15.4) {Group type};
  \node[anchor=west,font=\sffamily\fontsize{4.4}{5.3}\selectfont,text=LBMuted]
    at (44.9,18.5) {Groups};

  \foreach \t/\groups/\accent in {
    1/{1,2,3,4}/LBBlue,2/{5,6}/LBOrange,3/{7,8}/LBMuted,
    4/{9,10}/LBMuted,5/{11}/LBMuted,6/{12}/LBMuted,
    7/{13,14}/LBPurple,8/{15}/LBMuted,9/{16}/LBTeal}{%
    \pgfmathsetmacro{\LBleft}{54.3+(\t-1)*6.2}
    \path[draw=LBBorder,fill=LBCellFill,line width=.2pt,rounded corners=.35mm]
      (\LBleft,13.6) rectangle ++(5.9,6.5);
    \node[font=\fontsize{4.7}{5.6}\selectfont,text=\accent]
      at ({\LBleft+2.95},15.3) {$t=\t$};
    \node[font=\sffamily\fontsize{4.3}{5.3}\selectfont,text=\accent]
      at ({\LBleft+2.95},18.4) {\groups};
  }
\end{tikzpicture}

%% file: app-unrelated-ub-working.tex
\section{Additional Details for the Unrelated-Machine Upper Bound}
\label{unrel:app}

\subsection{Proof of Lemma~\ref{unrel:lem:convex}}
\label{unrel:app:convex}

\begin{proof}[Proof of Lemma~\ref{unrel:lem:convex}]
As $h$ increases, $r(t)$ decreases. Therefore
$h'(t)=c\varphi(r(t))$ is nonincreasing, proving concavity.
To prove convexity of its exponential, for every $u\ge1$ observe that
\[
 u\varphi(M/u)=M\,\frac{\varphi(M/u)}{M/u}
\]
is nondecreasing in $u$ by Lemma~\ref{unrel:lem:profile-2}, including
when $M/u<1$. In that final range it is the constant
$M\varphi(1)$. It follows that
\[
 \frac{d}{dt}\exp(h(t))
 =c\exp(h(t))\,\varphi(M\exp(-h(t)))
\]
is nondecreasing in $t$. Thus $\exp(h(t))$ is convex.
The increment claim follows by integrating this nondecreasing
derivative over an interval of fixed length.
\end{proof}

\subsection{Removing knowledge of the optimum}
\label{unrel:sec:doubling}

Let
\[
 \Gamma_M=\frac{\ln M+H_M}{c},\qquad c=\ln(3/2).
\]
Lemmas~\ref{unrel:lem:potential-bound} and~\ref{unrel:lem:recover}
immediately give the following.

\begin{lemma}[Unit-scale guarantee]
\label{unrel:lem:known}
If the jobs in a run admit an integral assignment of norm at most $1$,
then the greedy algorithm \eqref{unrel:eq:greedy} gives
\[
 \Phi(L)\le T_M:=M(1+H_M),\qquad
 \Psi(L)\le \Gamma_M.
\]
\end{lemma}

We use the standard doubling trick with a guess $B$ for the optimum.
Let $\sigma_j=\varphi(1)\min_i p_{ji}$ be the minimum norm cost of
job $j$ alone. Assign jobs with $\sigma_j=0$ to the zero-time option
of smallest index,
and initialize $B=\sigma_j$ at the first job with $\sigma_j>0$.
At scale $B$, run Algorithm~\ref{unrel:alg:greedy} with processing
times $p_{ji}/B$, keeping normalized loads $L$ for the current phase
only. If a tentative greedy assignment would make $\Phi(L)>T_M$,
end the phase before assigning that job, set
$B\leftarrow\max\{2B,\sigma_j\}$, reset $L=0$, and recompute its
assignment. Previous assignments remain unchanged. Since the
new scale is at least $\sigma_j$, Lemma~\ref{unrel:lem:known}
ensures that the job fits in the new phase.

Every phase maintains $\Phi(L)\le T_M$, so
Lemma~\ref{unrel:lem:recover} bounds its physical load cost by
$\Gamma_M B$. A failed threshold test certifies $B<\OPT$ by
Lemma~\ref{unrel:lem:known}. Since also $\sigma_j\le\OPT$,
every phase's scale is at most $2\OPT$. The scales at least double,
so, writing $B$ for the final scale, the triangle inequality gives
\[
 \Psi(L^\ALG)
 \le\Gamma_M(B+B/2+B/4+\cdots)
 \le2\Gamma_M B
 \le4\Gamma_M\OPT
 \le20\ln(2M)\,\OPT.
\]
The last inequality uses $H_M\le1+\ln M$.
If all jobs have a zero-time option, the algorithm has zero cost.
This proves Theorem~\ref{unrel:thm:main}.

\subsection{Extension to vector-valued load choices}
\label{unrel:sec:extension}
\label{unrel:sec:vector-options}

Suppose job $j$ reveals a nonempty finite set of load vectors
$\mathcal V_j\subseteq\R_{\ge0}^M$. The algorithm immediately
chooses one vector $v_j\in\mathcal V_j$, and the objective is
$\Psi(\sum_j v_j)$ for a fixed symmetric norm $\Psi$.
At scale $B>0$, maintain the normalized loads
$L$ of the current phase and choose
\[
 v_j\in\argmin_{v\in\mathcal V_j}
       \{\Phi(L+v/B)-\Phi(L)\},
\]
breaking ties deterministically.

The proof of Lemma~\ref{unrel:lem:greedy-comparison} applies
unchanged: the offline vector is an available choice, and the
coordinatewise convexity and telescoping argument requires only
nonnegative increments. No step requires an increment to have
only one nonzero coordinate. The subsequent potential and norm
bounds therefore give the same unit-scale guarantee of
Lemma~\ref{unrel:lem:known}.

Apply the doubling rule from Appendix~\ref{unrel:sec:doubling} with
$\sigma_j=\min_{v\in\mathcal V_j}\Psi(v)$, choosing a zero vector
whenever one is available. By monotonicity, $\sigma_j$ is again
a lower bound on the offline optimum. The same analysis gives
competitive ratio $4\Gamma_M\le20\ln(2M)$, independently of the
number of options per job. For explicitly listed options, the
greedy choice is found by evaluating each option's potential increase.

%% file: app-related-others-working.tex
\section{Additional Details for the Related-Machine Upper Bound}
\label{relub:app:others}

\subsection{Reduction from arbitrary machines to dyadic groups}
\label{relub:app:machines}

\begin{proof}[Proof of Lemma~\ref{relub:lem:machines}]
Let the original speeds be $v_1\ge\ldots\ge v_M>0$, and set
$M'=2^{\lfloor\log_2 M\rfloor}$. Create virtual groups
\[
 G_0=\{1\},\qquad
 G_g=\{2^{g-1}+1,\ldots,2^g\}\quad
 (1\le g\le\lfloor\log_2 M\rfloor),
\]
with common group speed $s_g=v_{2^g}$, including $s_0=v_1$.
Use the symmetric norm
$\Psi'(x)=\Psi(x,0^{M-M'})$ on the virtual instance.
Implement a virtual assignment to machine $i$ on the original
machine with the same index. That original machine is at least
as fast, so the actual norm cost is no larger than the virtual cost.

It remains to show $\OPT_{\mathrm{virtual}}\le2\OPT$.
Take any integral original schedule and regard all jobs on a
machine as one bundle. Move the bundles of original machines
$1$ and $2$, when present, to $G_0$. For each $g\ge1$, move
the bundles of original machines
\[
 2^g+1,\ldots,\min\{2^{g+1},M\}
\]
to $G_g$, at most two bundles per target machine. There are enough
targets because this interval contains at most $2^g=2m_g$
machines. Every target's virtual speed is at least the speed of
each source mapped to it.

Color the bundles on each target with two colors, using distinct
colors if it receives two bundles. For either color, pad the
resulting virtual load vector to dimension $M$. After a permutation,
it is coordinatewise bounded by the original reference load
vector: each source contributes at most its original load and is
used once. Symmetry and monotonicity bound each color's norm by
the original norm. The triangle inequality bounds their sum by
twice that norm. Taking an optimal original schedule proves the
claim. The online implementation and preprocessing require only
the original speeds and norm.
\end{proof}

%% file: app-related-poly-working.tex
\section{Polynomial Preprocessing for Symmetric Norms}
\label{relub:app:preprocessing}

We compute the fixed weighted Euclidean approximation used in
Section~\ref{sec:related-ub}. 
We use the sign-invariant extension of the given symmetric norm $\Psi$
defined immediately before Section~\ref{relub:sec:model}. It acts on $M$
machine coordinates, whereas the ellipsoid we need acts on
$r=O(\log M)$ group coordinates. We pass between these spaces by
repeating each group load on its machines, as in
\eqref{relub:eq:group-norm}. The construction has three steps:
\begin{enumerate}
\item Use the ball-optimization oracle and the construction of
Chakrabarty and Swamy~\cite{CS19} to approximate $\Psi$ by the maximum
of polynomially many explicit ordered norms on $\R^M$.
\item Evaluate these ordered norms on repeated group vectors to
obtain norms on $\R^r$, preserving the approximation factor.
For each induced norm, construct a separation oracle that tests
whether a proposed diagonal ellipsoid in $\R^r$ lies inside its unit ball.
\item Run all these oracles to find an approximately maximum-volume
ellipsoid inside the intersection of the balls. John's theorem
then gives the required $O(\sqrt r)$-approximation.
\end{enumerate}
The ball-optimization oracle is used only in the first step.
The remaining computation uses the explicit ordered weights and
the $r=O(\log M)$ group counts.%

\subsection{From the ball oracle to polynomial-size  ordered norms}
\label{relub:app:oracle}
\label{relub:app:cs-representation}

For a fixed constant $\kappa\ge1$, a deterministic
$\kappa$-approximate \emph{ball-optimization oracle} takes
$w\in\mathbb Q_{\ge0}^M$ and returns a rational vector
$\widehat x\ge0$ satisfying
\begin{equation}\label{relub:eq:cs-oracle}
 \Psi(\widehat x)\le1,\qquad
 w^{\mathsf T}\widehat x\ge\frac1\kappa
 \max\{w^{\mathsf T}x:x\ge0,\ \Psi(x)\le1\}.
\end{equation}
This oracle uses only nonnegative vectors, so replacing the original
norm by its sign-invariant extension does not change the oracle problem.

We assume polynomial-time oracle access to ball optimization, with rational inputs and outputs of polynomial bit complexity. The preprocessing runs in polynomial time and outputs positive rational coefficients \(\alpha_g\) of polynomial bit complexity.

\begin{proposition}\label{relub:prop:preprocessing}
Given a polynomial-time ball-optimization oracle for a monotone
symmetric norm $\Psi$, positive rational
coefficients $\alpha_g$ can be computed in polynomial time such that
\[
 \widetilde\Psi(z)\le Q(z):=\left(\sum_g\alpha_gz_g^2\right)^{1/2}
 \le O(\sqrt r)\,\widetilde\Psi(z)
 \qquad(z\in\mathbb R^r).
\]
The coefficients depend only on $\Psi$ and the group counts, and
have polynomial bit complexity.
\end{proposition}

We first work in the original space $\R^M$.
For nonnegative nonincreasing weights $w$, write
$\|x\|_w=\sum_{k=1}^M w_k|x|_k^\downarrow$.
Chakrabarty and Swamy~\cite[Theorem~5.4 in the full version]{CS19}
give a polynomial-time construction of a polynomial-size family
$\mathcal W$ of rational weights such that, after rescaling,
\begin{equation}\label{relub:eq:cs-approximation}
 \Psi(x)\le\max_{w\in\mathcal W}\|x\|_w
 \le C\Psi(x),\qquad C=\frac{5\kappa}{3}.
\end{equation}
Their guarantee holds on nonnegative vectors. Applying it to $|x|$
gives~\eqref{relub:eq:cs-approximation} for all $x\in\R^M$ under our
extension convention. The family can be constructed before
any jobs arrive.\footnote{To apply their theorem independently of
jobs, use a ball-oracle query at $e_1$ to scale $\Psi$ so that
$1/\kappa\le\Psi(e_1)\le1$. Take $\epsilon=1/4$, the singleton
feasible set $\{e_1\}$, and parameters $\mathrm{lb}=1/\kappa$ and
$\mathrm{ub}=\mathrm{hi}=1$. Their size-bound parameter is $\kappa M$,
and their extra term $\|x\|_1/(\kappa M)$ is at most $\Psi(x)$.
Rescaling the weights and restoring the original normalization
gives~\eqref{relub:eq:cs-approximation}.}

We now transfer this approximation to group coordinates.
Recall that the group counts are $1,1,2,4,\ldots$.
Let $R:\R^r\to\R^M$ expand group loads into machine loads:
\[
 Rz=\bigl(z_0,\ z_1,\ \underbrace{z_2,z_2}_{2},\
          \underbrace{z_3,z_3,z_3,z_3}_{4},\ \ldots\bigr).
\]
The pattern stops at $G_{r-1}$; in particular, $z_0$ and $z_1$
each occur only once. Pad with zeros if fewer than $M$ machines
are included.
Thus the group norm defined in~\eqref{relub:eq:group-norm} is
$\widetilde\Psi(z)=\Psi(Rz)$. Each ordered norm on $\R^M$
likewise induces the norm $z\mapsto\|Rz\|_w$ on $\R^r$.
Define their maximum by
\[
 \widehat\Psi(z):=\max_{w\in\mathcal W}\|Rz\|_w.
\]
Substituting $x=Rz$ into~\eqref{relub:eq:cs-approximation} gives
\begin{equation}\label{relub:eq:cs-group-approximation}
 \widetilde\Psi(z)\le\widehat\Psi(z)\le C\widetilde\Psi(z)
 \qquad(z\in\R^r).
\end{equation}
This transition incurs no additional approximation loss.

Recall that the \emph{unit ball} of a norm $\|\cdot\|$ on $\R^r$
is $K=\{z:\|z\|\le1\}$. It is a compact convex set with nonempty
interior and $K=-K$. This central symmetry follows from the norm
axioms and is distinct from invariance under individual coordinate
sign changes. The unit ball determines the norm through
\[
 \|z\|=\inf\{t>0:z\in tK\},
\]
where $tK$ is $K$ scaled by a factor of $t$. Thus the norm measures
how much its unit ball must be scaled to contain the given vector;
a smaller unit ball corresponds to a larger norm.
For $\widehat\Psi$, the unit ball is
\[
 K=\{z\in\R^r:\widehat\Psi(z)\le1\}
 =\bigcap_{w\in\mathcal W}\{z\in\R^r:\|Rz\|_w\le1\}.
\]
John's theorem (Theorem~\ref{relub:thm:john}) therefore applies to
this centrally symmetric convex body in dimension $r$, giving
the factor $\sqrt r$. Moreover, each ordered norm depends only on
absolute coordinates, so $K$ is invariant under individual group-coordinate
sign changes. Uniqueness of the maximum-volume inscribed ellipsoid
therefore makes it diagonal, as in Section~\ref{relub:sec:algorithm}.

\subsection{A separation oracle for one ordered norm}
\label{relub:app:ordered-separation}

Fix one weight vector $w\in\mathcal W$, with
$w_1\ge\cdots\ge w_M\ge0$, and consider the induced group norm
$z\mapsto\|Rz\|_w$ on $\R^r$.
Write $u_g=t_g^2$ for the squared semiaxis lengths, where $t_g$
denotes a semiaxis length as in Section~\ref{relub:sec:algorithm}.
Parameterize the ellipsoid by $u=(u_g)_g$:
\[
 E(u)=\left\{z\in\R^r:\sum_g z_g^2/u_g\le1\right\},\qquad u_g>0.
\]
We need to decide whether $\|Rz\|_w\le1$ for
\emph{every point $z$ of $E(u)$}.

First fix $z$. Pairing larger weights with larger absolute loads
maximizes the weighted sum. Each group $G_g$ contributes $m_g$
copies of $|z_g|$ to the expanded vector, so this maximizing
arrangement can keep each group's copies consecutive, breaking
ties by group. Thus an optimal assignment of weights has one
consecutive block per group.

For an ordering $\pi$ of the groups, assign the first $m_{\pi(1)}$
weights to the first group, the next $m_{\pi(2)}$ weights to the
second group, and so on. Let $b_{\pi,g}$ be the sum of the weights
assigned to $G_g$. The preceding argument shows that, for every
fixed $z$,
\[
 \|Rz\|_w=\max_\pi\sum_g b_{\pi,g}|z_g|,
\]
with equality attained by ordering the groups by nonincreasing
$|z_g|$. Now fix $\pi$. For every $z\in E(u)$, Cauchy--Schwarz gives
\[
 \sum_g b_{\pi,g}|z_g|
 \le\left(\sum_g b_{\pi,g}^2u_g\right)^{1/2}
     \left(\sum_g\frac{z_g^2}{u_g}\right)^{1/2}
 \le\left(\sum_g b_{\pi,g}^2u_g\right)^{1/2}.
\]
This upper bound is attained by
\[
 z_g^*=\frac{b_{\pi,g}u_g}
                  {\sqrt{\sum_h b_{\pi,h}^2u_h}}.
\]
Indeed, $\sum_g(z_g^*)^2/u_g=1$, so $z^*\in E(u)$, and both
inequalities are equalities. If the denominator is zero, the
objective is identically zero. We can maximize over $z$ and $\pi$
in either order, since both range over all feasible pairs. Hence
\[
 \begin{aligned}
 \max_{z\in E(u)}\|Rz\|_w
 &=\max_\pi\max_{z\in E(u)}\sum_g b_{\pi,g}|z_g|\\
 &=\max_\pi\left(\sum_g b_{\pi,g}^2u_g\right)^{1/2}.
 \end{aligned}
\]
Consequently, $E(u)$ lies in the unit ball of this induced group norm if and only if
\begin{equation}\label{relub:eq:ordered-ellipsoid-feasible}
 \sum_g b_{\pi,g}^2u_g\le1
 \qquad\text{for every group ordering }\pi.
\end{equation}
Each ordering therefore gives a linear constraint on $u$;
this is why we use squared semiaxis lengths as the variables.

We can find the most violated constraint without enumerating all
$r!$ orderings. For a set $S$ of group indices, let
$m(S)=\sum_{g\in S}m_g$. Define $V(S)$ as the maximum value of
the left-hand side when the groups in $S$ occupy the first $m(S)$
rank positions. Set $V(\emptyset)=0$ and compute
\begin{equation}\label{relub:eq:ordered-separation-dp}
 V(S)=\max_{g\in S}\left\{
 V(S\setminus\{g\})+
 u_g\left(\sum_{k=m(S)-m_g+1}^{m(S)}w_k\right)^2
 \right\}\qquad(S\ne\emptyset).
\end{equation}
The recurrence chooses which group comes last. If
$V(\{0,\ldots,r-1\})>1$, backtracking returns an ordering and
hence a violated constraint in~\eqref{relub:eq:ordered-ellipsoid-feasible};
otherwise the ellipsoid is contained in the ball.
After precomputing prefix sums of $w$, this takes $O(r2^r)$
arithmetic operations. Since $2^r\le2M$, the oracle runs in polynomial time.

Running this oracle for every $w\in\mathcal W$ gives a polynomial-time
separation oracle for feasible diagonal ellipsoids $E(u)\subseteq K$.
Standard convex optimization via the ellipsoid method~\cite{GLS93}
computes in polynomial time a feasible $E(u)$ with
$\operatorname{vol}(E(u))\ge\operatorname{vol}(E^*)/1.2$,
where $E^*=E(u^*)$ is the maximum-volume inscribed ellipsoid.
This guarantees $E^*\subseteq2E(u)$.\footnote{
Set $a_g=u_g/u_g^*$. Optimality of $\sum_g\ln u_g$ over the
convex feasible region gives $\sum_g a_g\le r$.
Together with the volume guarantee, this yields
\[
 \sum_g(a_g-1-\ln a_g)\le2\ln(1.2).
\]
Each summand is nonnegative; if $a_g\le1/4$, it is at least
$\ln4-3/4>2\ln(1.2)$. Hence $u_g>u_g^*/4$ for every $g$,
proving the inclusion.
}
John's theorem therefore gives
$E(u)\subseteq K\subseteq2\sqrt r\,E(u)$.
Set $\alpha_g=1/u_g$, so that $E(u)$ is the unit ball of $Q$.
By \eqref{relub:eq:cs-group-approximation},
\[
 \widetilde\Psi(z)\le\widehat\Psi(z)\le Q(z)
 \le2\sqrt r\,\widehat\Psi(z)
 \le2C\sqrt r\,\widetilde\Psi(z),
\]
proving Proposition~\ref{relub:prop:preprocessing}.

%% file: app-related-lb-working.tex
\section{Illustration of the Related-Machine Reduction at Depth Two}
\label{rellb:app:depth-two}

At $d=2$, there are $R=16$ groups and $B=16384$.
Order coordinates lexicographically within each request type in
Figure~\ref{rellb:fig:LB-2}. The following array gives the group for
each coordinate $(a,b)$ of the allocation game and row $a$ is block $a$:
\[
\begin{array}{c|cccc}
 & b=1 & b=2 & b=3 & b=4\\ \hline
a=1 & G_1 & G_2 & G_5 & G_7\\
a=2 & G_3 & G_4 & G_6 & G_8\\
a=3 & G_9 & G_{10} & G_{11} & G_{12}\\
a=4 & G_{13} & G_{14} & G_{15} & G_{16}
\end{array}
\]
Every entry represents $B^{4g}$ machines of speed $B^{t(g)-2g}$,
where the type is given in Figure~\ref{rellb:fig:LB-2}. For instance,
$G_5$ has $B^{20}$ machines of speed $B^{-8}$, and $G_{14}$ has
$B^{56}$ machines of speed $B^{-21}$. All 16 groups are present,
including groups whose request types do not arrive.

Consider the same realization as Figure~\ref{rellb:fig:LB-1}:
$I=(\{1,2\},\{3\})$, $J=(\{1,2\},\{4\})$, and $K=2$.
Its four requests become the following four batches, arriving in
the order:
\begin{center}
\begin{tabular}{ccccc}
\toprule
Type $t$ & Group indices $Q_t$ & Jobs $n_t$ & Size $p_t$ & Volume $n_tp_t$\\
\midrule
$1$ & $\{1,2,3,4\}$ & $B^{16}$ & $B^{-15}$ & $B$\\
$2$ & $\{5,6\}$ & $B^{24}$ & $B^{-22}$ & $B^2$\\
$7$ & $\{13,14\}$ & $B^{56}$ & $B^{-49}$ & $B^7$\\
$9$ & $\{16\}$ & $B^{64}$ & $B^{-55}$ & $B^9$\\
\bottomrule
\end{tabular}
\end{center}
For comparison with the uniform allocation in Figure~\ref{rellb:fig:LB-1},
split each batch equally among its corresponding groups. By
\eqref{rellb:eq:example-average-load}, the resulting average loads are
\[
 \overline L_g=
 \begin{cases}
  1/(4B^{2g}), & g\in\{1,2,3,4\},\\
  1/(2B^{2g}), & g\in\{5,6,13,14\},\\
  1/B^{32}, & g=16,\\
  0, & \text{otherwise}.
 \end{cases}
\]
Thus the scaled averages $y_g=B^{2g}\overline L_g$, arranged in the
array above, reproduce the left matrix of Figure~\ref{rellb:fig:LB-1}
and have $H_2(y)=9/4$. This describes group averages. The integral
loads within a group need not be equal.

An offline integral schedule sends the four batches, respectively,
to $G_2,G_5,G_{13},G_{16}$, evenly within each chosen group.
The numbers of jobs per machine are $B^8,B^4,B^4,1$, respectively,
and their loads are $B^{-4},B^{-10},B^{-26},B^{-32}$. Consequently
$L=E(y^*)$, where
\[
 y^*_2=y^*_5=y^*_{13}=y^*_{16}=1,
 \qquad y^*_g=0\quad\text{for all other }g.
\]
These are precisely the four ones in the right matrix of
Figure~\ref{rellb:fig:LB-1}. Hence $H_2(y^*)=1$, and Lemma~\ref{rellb:lem:embedding}
gives $\Psi(L)\le2$. The example shows how decisions in the allocation game
become choices among machine groups, while the powers of $B$
convert a unit allocation in the game into a group load of $B^{-2g}$.